%% file: virgoIV.tex
\documentclass[twocolumn,resetfootnote]{aastex702}
\usepackage{amsmath}
\usepackage{graphicx}
\usepackage{xcolor}

\newcommand{\obj}{Virgo~IV}
\newcommand{\kms}{\ensuremath{\mathrm{km\,s^{-1}}}}
\newcommand{\masyr}{\ensuremath{\mathrm{mas\,yr^{-1}}}}
\newcommand{\feh}{\ensuremath{[\mathrm{Fe/H}]}}
\newcommand{\sigv}{\ensuremath{\sigma_v}}
\newcommand{\sigfeh}{\ensuremath{\sigma_{[\mathrm{Fe/H}]}}}
\newcommand{\rh}{\ensuremath{r_{1/2}}}
\newcommand{\gaia}{\textit{Gaia}}

\input{numbers}
\graphicspath{{figures/}}

\makeatletter\let\aasEndDeluxetable\enddeluxetable
\def\enddeluxetable{\aasEndDeluxetable\ifappendixon\if@two@col@app\else\onecolumngrid\fi\fi}\makeatother

\shorttitle{\obj\ dwarf galaxy}
\shortauthors{Wechsler et al.}

\begin{document}

\title{\obj: A Diffuse Dwarf Galaxy Hidden in the Sagittarius Stream}

\input{authors}

\begin{abstract}
  Imaging searches for faint Milky Way satellites are complicated by the Sagittarius stream, whose old, metal-poor stars resemble satellite populations at similar distances. We report \obj, a diffuse Milky Way satellite coincident with the Sagittarius leading arm, identified and characterized with Legacy Surveys imaging, \gaia\ astrometry, and DESI spectroscopy. RR Lyrae stars place it at \Dkpc\ kpc, near the Sagittarius stream's distance in this region. It has $M_V = $ \MV, a circularized half-light radius of \RhPc\ pc, and a mean surface brightness within this radius of $\mu_V = $ \MuV\ mag\,arcsec$^{-2}$. Stars selected by their DESI velocities and \gaia\ proper motions, without a spatial prior, coincide with the photometric overdensity. Their systemic velocity, \Vsys\ \kms, is \DvSgr\,\kms\ above the median of nearby Sagittarius stream stars. Together with the proper motion, it implies counter-rotation relative to Sagittarius, strongly disfavoring a Sagittarius-debris origin. The \NGiantVelW\ member giants have mean $\feh = $ \Feh\ and an intrinsic metallicity spread. We find \SigVNullSig$\sigma$ evidence for a nonzero velocity dispersion, $\sigv=$ \SigVPostPm\,\kms. If the system is in dynamical equilibrium, this dispersion implies a mass-to-light ratio within the half-light radius of order \MLhalfOrder\,$M_\odot/L_{V,\odot}$, indicating a dark-matter-dominated galaxy. Its large size, low surface brightness, kinematics, and metallicities together identify \obj\ as a dwarf galaxy rather than a star cluster. Multi-epoch spectroscopy of more giants can refine the velocity dispersion, test for binaries, and constrain the metallicity spread; deeper imaging can test whether tides produced its diffuse structure.
\end{abstract}


\section{Introduction}\label{sec:intro}
The faintest Milky Way dwarf galaxies inhabit the smallest dark-matter halos known to host galaxies, constraining galaxy formation and dark matter through their abundance, structure, and kinematics \citep{bullock2017,wechslertinker2018,simon2019,nadler2020,nadler2021}.
The number of known Milky Way dwarf galaxies has grown from \NDwarfPre\ before 2005 to $\sim$\NDwarfAll\ today, largely through imaging searches for resolved stellar overdensities \citep{drlicawagner2020,pace2025,cerny2026a,cerny2026b}.
Discoveries span SDSS \citep{willman2005,belokurov2007}, DES
\citep{bechtol2015,koposov2015,drlicawagner2015}, Pan-STARRS1 \citep{laevens2015}, ATLAS \citep{torrealba2016},
Hyper Suprime-Cam (HSC; \citealt{homma2024}), DELVE \citep{mau2020,cerny2023,tan2026census}, and UNIONS \citep{smith2024}.

The Sagittarius stream \citep{majewski2003} complicates these searches. It wraps around the sky at Galactocentric distances of 20--100 kpc, with \SgrBandPct\% of cataloged members in a band covering about \SgrSkyPct\% of the sky \citep{belokurov2014,vasiliev2021}. Its old, metal-poor stars resemble those of faint satellites at similar distances, so satellites seen against the stream are difficult to distinguish from stream debris without kinematics. The ambiguity is particularly acute at low surface brightness ($\mu_V \gtrsim 30$ mag\,arcsec$^{-2}$), where imaging censuses remain incomplete \citep{drlicawagner2020,tan2026census}.

Some projected associations are physical. The compact, intermediate-age clusters Koposov~1 and PS1~1 were likely accreted with Sagittarius \citep{bellazzini2020,cerny2026a}. In contrast, the globular cluster NGC~7492 and its tails are kinematically distinct from the stream \citep{navarrete2026}.

Here we report \obj, a diffuse stellar overdensity at the position and approximate distance of the Sagittarius leading arm. We identified it in Legacy Surveys DR11 imaging (R.~H. Wechsler, in preparation).\footnote{The DELVE Dwarf Galaxy Quest search on Zooniverse independently discovered this candidate (C. Y. Tan and K. Overdeck, private communication).} It passes the \gaia\ DR4 co-moving group test of \citet{wechsler2026dr4vetting}. We combine imaging, RR Lyrae distances, \gaia\ astrometry, and Dark Energy Spectroscopic Instrument (DESI; \citealt{desi2022instr,desidr1})\footnote{DESI Collaboration Key Paper.\label{fn:desikp}} spectra to ask whether \obj\ is distinct from Sagittarius debris (\S\ref{sec:spec}) and whether it is a dwarf galaxy or a diffuse or disrupting star cluster (\S\ref{sec:nature}).

We name the system \obj\ after its constellation, following the convention for dwarf galaxies and candidates and the earlier Virgo~I--III \citep{homma2016,cerny2023,homma2024}. Stellar distances and radial velocities are heliocentric unless stated otherwise; orbital radii are Galactocentric. Imaging magnitudes $g_0$ and $r_0$ are dereddened using the maps of \citet{sfd1998} and the coefficients of \citet{schlafly2011}. Quoted \gaia\ $G$ magnitudes are not dereddened; we apply extinction corrections when deriving absolute magnitudes and distances. Unless stated otherwise, quoted values are posterior medians with 16th--84th percentile intervals.

\section{Data}\label{sec:data}

\paragraph{Imaging}
We use DESI Legacy Imaging Surveys DR11 $gr$ photometry \citep{dey2019}.
DECam Legacy Survey (DECaLS) imaging and deeper observations targeting the Palomar~5 stream \citep{bonaca2020} together reach a median $5\sigma$ point-source depth of $g=$ \DepthG~mag.
We exclude regions masked for bright stars, saturation, large galaxies, or star clusters.

Following the DR11 search, we select point sources with $-0.5 < (g-r)_0 < 1.0$, $g_0 < 24.3$, $r_0 < 23.8$, and $\mathrm{S/N} > 10$ in both bands. The color range spans an old, metal-poor population from the blue horizontal branch (BHB) to the tip of the red giant branch (Figure~\ref{fig:discovery}) and excludes redder disk stars.
These cuts select \NPhotSixty\ stars within 60$'$ of \obj.

\paragraph{Spectroscopy}
DESI \citep{desi2016,desi2016b,desi2022instr,silber2023,
miller2024,poppett2024} is a multi-object spectrograph whose
primary dark-time survey measures the expansion history
and structure of the universe \citep{desi2024vii,desidr2bao}.\textsuperscript{\ref{fn:desikp}} DESI is also conducting a Milky Way Survey, measuring radial velocities and metallicities for millions of stars to $r \approx 20$ \citep{cooper2023}.  DESI spectra have been used to study Milky Way dwarf galaxies \citep{ding2025,yang2025,qiu2026,sestito2026} and stellar streams \citep{valluri2025,aganze2025,mohammed2026,jarvis2026}.

We use spectra from DESI's main bright and backup programs, including observations targeting the Sagittarius leading arm.
The backup program observes bright stars when conditions are too poor for the main survey \citep{cooper2023,dey2026backup}. The target selection, survey validation, survey operations, and spectroscopic pipeline are described by \citet{myers2023}, \citet{desi2024sv}, \citet{schlafly2023}, and \citet{guy2023}, respectively.

We characterize the surrounding Sagittarius stream using public DESI DR1 spectra \citep{desidr1,koposov2026}. For the \obj\ membership analysis, we use an internal DESI
compilation (called Matterhorn) containing additional stars and exposures beyond
DR1. These additional observations are expected to be released with DESI DR3
after updated processing.

We use radial velocities, effective temperatures, surface gravities, and uncorrected \feh\ from \texttt{rvspecfit}
(version 0.9.3, PHOENIX-based templates; \citealt{koposov2019,koposov2024}; Appendix~\ref{app:fehrvs}).
Fitting individual exposures lets us reject failed or flagged fits and assign exposure-specific velocity errors
(Appendix~\ref{app:model}). Following \citet{koposov2026}, these are
$(\epsilon_v^2+f^2)^{1/2}$, with pipeline error $\epsilon_v$ and floors $f=1.0$ and 2.0\,\kms\ for bright and backup exposures, respectively.
Appendix~\ref{app:sigvsys} tests these errors against repeat observations near \obj.

We combine exposures by inverse variance, matching \gaia\ source identifiers across DESI target identifiers and programs.
We use coadds for calcium-triplet metallicities (\S\ref{sec:feh}); \S\ref{sec:members} defines the membership sample.

\paragraph{Astrometry and variable stars}
We use \gaia\ DR4 proper motions and parallaxes
\citep{gaia2016,gaiadr3,gaiadr4,hernandez2026,fabricius2026}, matching DESI stars through the DR4 crossmatch to their \gaia\ DR3 source
identifiers. We use the parallaxes to reject nearby foreground stars (\S\ref{sec:members}). The adopted distance fit uses RR Lyrae stars from the \gaia\
DR3 Specific Objects Study (SOS) catalog \citep{clementini2023}. We also use
the Pan-STARRS1 \citep{sesar2017} and Zwicky Transient Facility (ZTF; \citealt{huang2022}) RR Lyrae
catalogs for the comparisons described in Appendix~\ref{app:distance}.

\section{Photometric Characterization}\label{sec:structure}
\subsection{Detection and spatial structure}
We identified \obj\ in a search of Legacy Surveys DR11 imaging
(R. H. Wechsler, in preparation) using the matched-filter
likelihood implemented in \texttt{ugali}
\citep{bechtol2015,drlicawagner2020}. The search weights stars by their consistency with an old, metal-poor PARSEC isochrone \citep{bressan2012}.
The \texttt{ugali} detection statistic, $\mathrm{TS}$, is twice the difference in log likelihood between the satellite-plus-background and background-only models.
Its square root approximates the local detection significance in Gaussian standard deviations \citep{drlicawagner2020}.
For \obj, $\sqrt{\rm TS}=$ \PSearchSqrtTsR, well above the search threshold of \SearchThresh.

\begin{figure*}
\centering
\includegraphics[width=\textwidth]{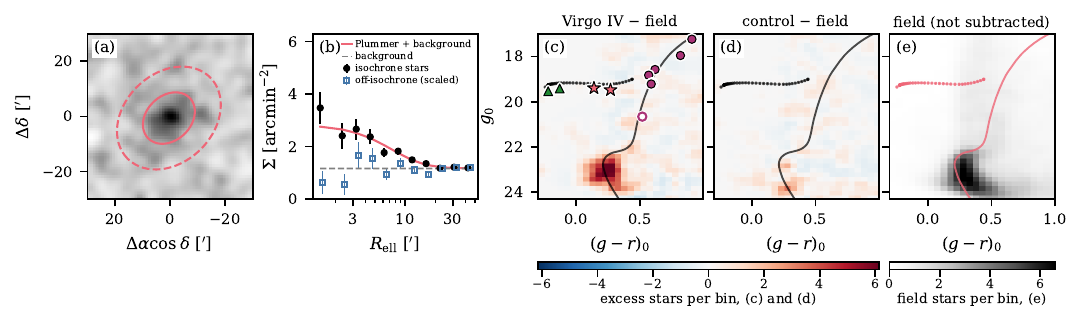}

\caption{
\obj\ is a localized excess of old, metal-poor stars in DR11 imaging, with no comparable excess at control positions along the Sagittarius stream. (a) Smoothed density of isochrone-selected stars at $22 < g_0 < 23.8$, the sample of the
structural fit, with ellipses at $a_h$ (solid) and $2a_h$ (dashed).
(b) Radial profile of the stars in (a) in elliptical annuli (black) with the posterior-median model (red: Plummer plus
background; gray dashed: background); open blue squares show stars at the same magnitudes outside the isochrone mask,
scaled to the same outer density, with Poisson errors.
(c) Smoothed, background-subtracted color--magnitude diagram
of stars passing the catalog cuts (\S\ref{sec:data}) within
the half-light ellipse. We subtract
the area-scaled local field at $20'$--$50'$
(red: excess; blue: deficit).
Overplotted symbols show the DESI stars in
Table~\ref{tab:members}, including those outside this ellipse:
purple circles are giants, green triangles are BHB stars,
and red stars are RR Lyrae stars. Giants Nos.~\FigOneOverlapNos\ ($g_0\approx\FigOneOverlapG$) overlap. The RR Lyrae photometry is
from the DR11 catalog.
Filled symbols mark stars selected by both the spatial-prior ($p_{\rm mem}>0.5$) and kinematics-only ($p_{\rm kin}>0.5$)
models (\S\ref{sec:spec}); the open symbol marks the giant outside $2a_h$ (No.~\OutNo), selected only by the kinematics-only model. Photometric errors for these stars are smaller than the symbols. (d) The corresponding background-subtracted diagram at the
control position with the most significant turnoff excess
among \TnCtlN\ positions along the Sagittarius stream,
using the same aperture, background annulus, smoothing,
and color scale as (c) (Appendix~\ref{app:assoccal}). (e) The field color--magnitude diagram at $20'$--$50'$
around \obj, scaled to the area of (c) and shown in gray because, unlike (c) and (d), it is not background-subtracted. Its turnoff includes that of the Sagittarius stream (\S\ref{sec:sgr}). The
curve in (c)--(e) is a 13.5 Gyr, $\feh = -2.2$, $[\alpha/{\rm Fe}] = +0.4$ Dartmouth isochrone \citep{dotter2008} at
the RR Lyrae distance, with horizontal-branch points from the PARSEC search populations (Appendix~\ref{app:imaging}).\label{fig:discovery}}
\end{figure*}

\obj\ appears as a concentration of isochrone-selected stars (Figure~\ref{fig:discovery}a), with a radial profile
that rises toward its photometric center (Figure~\ref{fig:discovery}b). Within its
half-light ellipse (semi-major axis $a_h$, fitted below), the color--magnitude diagram minus the area-scaled
local field (a $20'$--$50'$ annulus) shows an excess of subgiant, turnoff, and upper main-sequence stars along an old, metal-poor isochrone
at the RR Lyrae distance (Figure~\ref{fig:discovery}c; \S\ref{sec:distance}).

The search uses the full isochrone from the giant branch to the depth limit.
For the structural fit, we use only stars with $22<g_0<23.8$, where the excess is most prominent relative to the field.
The color mask around the PARSEC isochrones allows for photometric errors and differences between modeled and observed colors.
The faint limit is \CmpMargin\ mag brighter than the local dereddened $5\sigma$ depth, reducing sensitivity to completeness variations (Appendix~\ref{app:imaging}).

These cuts retain \NstarsFit\ stars within $55'$, mostly field and Sagittarius stars.
We fit an elliptical Plummer profile \citep{plummer1911,martin2008} with free center, half-light semi-major axis, ellipticity, position angle, and normalization, plus a linearly varying background.
We use a Poisson likelihood for counts in 1$'$ cells, accounting for incomplete coverage, and sample the posterior with \texttt{emcee} (\citealt{emcee}; Appendix~\ref{app:imaging}).

The fitted Plummer profile
contains \Nsys\ stars in this magnitude and color selection. It has a half-light semi-major axis of $a_h = $ \Rah$'$,
a circularized half-light radius of $\rh = $ \Rh$'$ (Figure~\ref{fig:discovery}b), and an ellipticity of
$\epsilon=$ \Ell. The ellipticity is consistent with zero, and no background gradient is significantly detected
(Appendix~\ref{app:imaging}; Table~\ref{tab:props}).

Despite the Sagittarius turnoff at nearly the same colors and magnitudes (Figure~\ref{fig:discovery}e), the photometric excess is spatially localized.
Using the same selection as in the structural fit, we find an excess of \TnVExcessOneAh\ stars within the half-light ellipse relative to the area-scaled local field. The largest excess at any of the \TnCtlN\ control positions along the stream is \TnCtlMaxExcessOneAh\ stars (Figure~\ref{fig:discovery}c,d; Appendix~\ref{app:assoccal}).

The DESI membership and RR Lyrae distance fits use a 60$'$ circle (about \FitRegionOverAhW\ times $a_h$).
We assess concentration within the $2a_h\approx\TwoAhArcmin'$ ellipse, enclosing \PlummerTwoAhPct\% of the fitted Plummer profile.
The surrounding-field distributions use annuli at $60'$--$180'$ for DESI and $60'$--$240'$ for RR Lyrae distances and proper motions (Appendix~\ref{app:distance}).

\subsection{Distance}\label{sec:distance}
Within \PRrlRadiusArcmin$'$ of \obj\ (about $2a_h$), the \gaia\ catalog contains \PRrlOnW\ RR Lyrae stars with
intensity-averaged magnitudes $18.9 < \langle G\rangle < 19.8$, compared with
\PRrlExpected\ expected from the surrounding field.
The smooth stellar-halo RR Lyrae density profile of \citet{medina2024} predicts only about \HaloRrlMax\ such stars, so nearly all of the field expectation comes from Sagittarius RR Lyrae.
Because Sagittarius contributes RR Lyrae stars at similar distances,
we infer the distance and membership jointly using a mixture model
for all \RrlMixNfit\ \gaia\ RR Lyrae stars within 60$'$ of \obj.

Distance moduli use intensity-averaged $G$ magnitudes from the \gaia\ RR Lyrae catalog \citep{clementini2023}, the
relation $M_G = 0.32\,\feh + 1.11$ \citep{muraveva2018}, the member giants' mean $\feh = $ \FehRrl\ (\S\ref{sec:feh}) applied to every
star, and extinction corrections evaluated at each star's position. We do not use DESI metallicities of the RR Lyrae
stars themselves because single-exposure metallicities of pulsating stars are unreliable.

The mixture's member component follows the fitted Plummer profile and has a common mean distance modulus with intrinsic scatter.
Its proper-motion mean is fixed to the systemic proper motion of the spectroscopic members; stars with DESI spectra also contribute a velocity likelihood centered on the systemic velocity, allowing for pulsation (Appendix~\ref{app:distance}).
We use the systemic velocity, proper motion, and mean metallicity of the spectroscopic members (\S\S\ref{sec:members} and \ref{sec:feh}) to infer the RR Lyrae distance. We then use this distance to correct for perspective rotation in the spatial-prior model.
The field distance-modulus and proper-motion distributions come from \gaia\ RR Lyrae stars at $60'$--$240'$.

We obtain a distance modulus of $m-M = $ \Dm\ mag, corresponding to $D = $ \Dkpc\ kpc. The total uncertainty is dominated by the \DmSys\ mag systematic term (statistical: \DmStat\ mag; Appendix~\ref{app:distance}). The mixture's expected number of RR Lyrae members is \RrlMixNmem\ (16th--84th percentile interval \RrlMixNmemLo--\RrlMixNmemHi), and \RrlMixNhalfW\ stars have membership probability $p_{\rm RR}>0.5$. At this distance, the circularized half-light radius is $\rh = $ \RhPc\ pc.

Alternative RR Lyrae calibrations give consistent distances
(Tables~\ref{tab:dist} and \ref{tab:rrl}; Appendix~\ref{app:distance}).
The largest shift comes from \citet{li2023}, whose distances
use light-curve metallicities: refitting the mixture gives
$m-M=$ \DmLiMix\ $\pm$ \DmLiMixErr\ mag (statistical),
still within $1\sigma$ of the adopted value.
The \NMemBhb\ BHB members (\S\ref{sec:members}) give
$m-M=\DmBhb\pm\DmBhbErr$ mag (statistical) from the
color--absolute-magnitude relation of \citet{bystrom2025},
also consistent with the RR Lyrae distance.

\begin{deluxetable}{lc}
\tabletypesize{\footnotesize}
\tablecaption{Properties of \obj\label{tab:props}}
\tablehead{\colhead{Property} & \colhead{Value}}
\startdata
$\alpha$, $\delta$ (J2000, deg) & \RaCen, \DecCen \\
$\ell$, $b$ (deg) & \PLDeg, $+$\PBDeg \\
$m - M$ (RR Lyrae) & \Dm \\
$D$ (kpc) & \Dkpc \\
$a_h$ (arcmin) & \Rah \\
$\rh$ (arcmin; pc) & \Rh; \RhPc \\
Ellipticity, $\epsilon$ & \Ell\tablenotemark{a} \\
$M_V$ & \MV \\
$\mu_V$ within \rh\ (mag\,arcsec$^{-2}$) & \MuV \\
$M_*$ ($M_\odot$) & \Mstar \\
Members, $p_{\rm mem} > 0.9$ ($> 0.5$) & \NMem\ (\NMemHalf) \\
$v_{\rm hel}$ (\kms) & \Vsys \\
$\mu_{\alpha*}$, $\mu_\delta$ (\masyr) & \PmRa, \PmDec \\
\sigv\ (\kms) &
\SigVPostPm\tablenotemark{b} \\
\feh\ (giants) & \Feh \\
\sigfeh\ (dex) &
\SigFehPostMed\tablenotemark{c} \\
Pericenter, apocenter (kpc)\tablenotemark{d} & \PeriV, \ApoV \\
\enddata

\tablenotetext{a}{The ellipticity is consistent with zero.}
\tablenotetext{b}{For a uniform prior on \sigv\ over 0--30\,\kms.
The data favor a nonzero dispersion at \SigVNullSig$\sigma$ (\S\ref{sec:sigv}).}
\tablenotetext{c}{Posterior median from the
\texttt{rvspecfit} metallicities of the \NGiantVelW\ member
giants; the 95\% credible interval is
\SigFehPostLo--\SigFehPostHi\,dex.
With membership held fixed, the spread persists when any one or two giants are omitted; its size depends mainly on
the most metal-poor giant and on the metallicity calibration (\S\ref{sec:feh}).}
\tablenotetext{d}{Minimum and maximum Galactocentric radii
over an integration approximately 3 Gyr backward and
0.25 Gyr forward in the Milky Way--LMC potential of
\citet{vasiliev2021}.}
\tablecomments{
Unless stated otherwise, values are posterior medians
with 16th--84th percentile uncertainties.
The systemic proper-motion uncertainties are statistical only; the orbits also include the \PmFloor\,\masyr\ allowance for
\gaia\ systematics (Appendix~\ref{app:distance}).
The stellar distance and radial velocity are heliocentric;
orbital radii are Galactocentric. The structural parameters describe the Plummer profile fitted to DR11 stars;
$a_h$ is the half-light semi-major axis and
$\rh=a_h\sqrt{1-\epsilon}$ is the circularized projected
half-light radius.
The stellar mass is inferred from the luminosity using the
adopted stellar-population mass-to-light ratio, $M_*/L_V=$ \MstarToLV\,$M_\odot/L_{V,\odot}$.
Kinematics and \feh\ are from the spatial-prior model (\S\ref{sec:members}).
}
\end{deluxetable}

\subsection{Luminosity and surface brightness}
\label{sec:sizelum}
We infer the integrated $V$-band luminosity from the \texttt{ugali} richness, $\lambda=$ \UgaliRichness, the model's total star count including stars below the detection limit, using the search's old, metal-poor PARSEC populations
(\citealt{bechtol2015,drlicawagner2020}; Appendix~\ref{app:imaging}).

Applying the same measurement to \MVCalN\ known dwarfs and candidates in DR11 gives a median difference from published absolute magnitudes (published minus ours) of \MVCalOff\ $\pm$ \MVCalOffErr\ mag, consistent with zero \citep{pace2025}.
The \MVCalScat\ mag scatter is comparable to that expected from measurement errors and stochastic sampling of the luminosity function (Appendix~\ref{app:imaging}).
We conservatively add this full scatter in quadrature with \obj's counting and distance uncertainties, obtaining $M_V=$ \MV\ and a mean surface brightness within \rh\ of $\mu_V=$ \MuV\ mag\,arcsec$^{-2}$; the calibration scatter dominates the uncertainty.

The population model's $M_*/L_V=$ \MstarToLV\,$M_\odot/L_{V,\odot}$ gives a stellar mass of \Mstar\,$M_\odot$, with uncertainty propagated from the luminosity at fixed mass-to-light ratio.

\section{Membership and association with Sagittarius}\label{sec:spec}
Three mixture models serve different purposes. The spatial-prior model ($p_{\rm mem}$; \S\ref{sec:members}) defines members and systemic properties using position-dependent prior probabilities.
The kinematics-only model ($p_{\rm kin}$; \S\ref{sec:assoc}) tests whether stars selected without a spatial membership prior coincide with the photometric overdensity.
The RR Lyrae model ($p_{\rm RR}$; \S\ref{sec:distance}) measures distance.

\subsection{Kinematic members and bulk motion}\label{sec:members}
Within 60$'$ of \obj, we select stars with \gaia\ proper motions and DESI spectra that pass our quality cuts (Appendix~\ref{app:model}).
We keep candidate giants ($\log g<3.6$) and hot stars ($T_{\rm eff}>7000$ K), including BHB stars.
To reject nearby foreground stars, we require $\varpi/\sigma_\varpi<3$ and $\varpi<0.3$ mas where parallaxes are available.

We fit the \NFitRegion\ selected stars with a mixture of members and field stars (Appendix~\ref{app:likelihood}).
Members have Gaussian velocity, proper-motion, and metallicity distributions, with intrinsic dispersions \sigv\ and \sigfeh.
We account for perspective rotation in the member velocities using the RR Lyrae distance and the initial fit to the bulk motion (Appendix~\ref{app:likelihood}).
Giants contribute all three observables, BHB stars velocities and proper motions, and RR Lyrae stars only proper motions.
The field distribution is a kernel density estimate from stars at $60'$--$180'$, including Sagittarius and halo stars and retaining correlations among observables.

Prior membership probabilities follow the relative densities of a circular Plummer profile and a uniform field.
The photometric center and circularized half-light radius are fixed; only the relative normalization is fitted.
At the maximum-likelihood parameters, $p_{\rm mem}$ is the member component's fraction of each star's total mixture likelihood.

\begin{figure*}
\centering
\includegraphics[width=\textwidth]{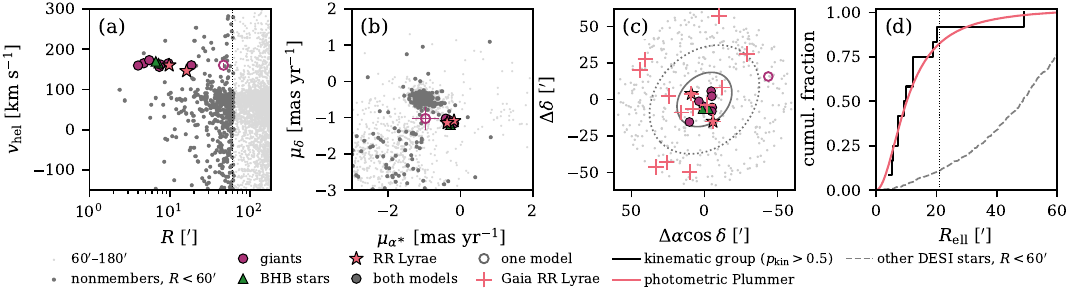}
\caption{A group selected from DESI kinematics coincides with the photometric overdensity. (a) Heliocentric velocity against
projected radius and (b) \gaia\ DR4 proper motions, for giants and BHB stars at $60'$--$180'$ (light gray; mostly the
Sagittarius stream), nonmembers within $60'$ (dark gray), and the stars of Table~\ref{tab:members} with errors (giants, purple
circles; BHB stars, green triangles; RR Lyrae stars, red stars). Filled symbols are selected by both models; the open
symbol is the outer giant, selected only by the kinematics-only model. In (a) the dotted line marks
$60'$, the edge of the 60$'$ fit region; RR Lyrae velocities depend on pulsation phase and enter only the RR Lyrae distance model
(\S\ref{sec:distance}).
(c) Positions of the \SpN\ stars with $p_{\rm kin} > 0.5$ in
the kinematics-only model of \S\ref{sec:assoc}
(symbols by type, as in a and b), over the other DESI stars within 60$'$ (gray) and
the photometric ellipse at $2a_h$ (gray solid) and $4a_h$ (gray dotted), with \gaia\ RR Lyrae stars at the horizontal-branch
magnitude, $18.9 < G < 19.8$ (red plus signs).
(d) Cumulative distribution of the selected stars' elliptical radii
(black), compared with the photometric Plummer profile (red) and
the remaining DESI stars within 60$'$ (dashed), which trace DESI's
spatial sampling. The dotted line marks $2a_h$.}
\label{fig:kinassoc}
\end{figure*}

The model identifies \NMemHalf\ stars with $p_{\rm mem}>0.5$:
\NMemGiant\ giants, \NMemBhb\ BHB stars, and \NMemRrl\ RR Lyrae stars
(Figure~\ref{fig:kinassoc}a,b; Table~\ref{tab:members}).
The members have a systemic velocity of \Vsys\,\kms, from the velocities of the giants and BHB
stars, and a systemic proper motion of (\PmRa, \PmDec)\,\masyr, from all three stellar types.
Although membership uses no color--magnitude information, the high-probability giants lie along the Dartmouth
isochrone in Figure~\ref{fig:discovery}c. Table~\ref{tab:members} also lists an outer giant of uncertain membership,
selected only by the kinematics-only model (\S\ref{sec:assoc}).

\subsection{Spatial association of the kinematic group}\label{sec:assoc}
A simple kinematic window tests whether stars moving with \obj\ are concentrated on the photometric overdensity.
Of the \NFitRegion\ DESI stars within 60$'$, \BoxNSel\ lie within \BoxDv\,\kms\ and \BoxDpm\,\masyr\ of the systemic velocity and proper motion (\S\ref{sec:members}).
For RR Lyrae stars we apply only the proper-motion cut.
The \BoxNSel\ stars comprise the \NMemHalf\ spatial-prior members and RR Lyrae star \RrlOutNo\ (Table~\ref{tab:rrl}).
The outer giant lies outside the proper-motion window.
All \BoxNSel\ lie inside the $2a_h$ ellipse, compared with \BoxExpIn\ expected from the spatial distribution of the remaining DESI stars.
When we vary the width of the kinematic window, at most three selected stars lie outside the ellipse (Appendix~\ref{app:assoccal}).

We use a spatial prior to estimate the systemic motion that defines this window. As a check, we also fit the velocities and proper motions within 60$'$ using a constant membership prior and no metallicity term (Appendix~\ref{app:likelihood}).
This fit has multiple likelihood maxima. The highest-likelihood solution we find describes Sagittarius stars.
At the narrow \obj\ solution, $v=$ \KinNarrowV\,\kms, \SpN\ stars have $p_{\rm kin}>0.5$.
These are the \NMemHalf\ spatial-prior members and the outer giant.
All but the outer giant lie inside $2a_h$ (Figure~\ref{fig:kinassoc}c,d).

To test whether the same procedure produces comparable concentrations elsewhere, we initialize each fit at the most significant kinematic excess within 20$'$ of the trial center (Appendix~\ref{app:assoccal}).
This procedure recovers the narrow \obj\ solution.
None of \AnANcen\ stream control positions or \AnCOneN\ samples with shuffled kinematics yields a group as concentrated as \obj.
The association with the photometric overdensity is also supported by the co-moving group seen in \gaia\ DR3 and DR4 at the position and distance of \obj\ \citep{wechsler2026dr4vetting}.

\begin{figure}
\centering
\includegraphics[width=\columnwidth]{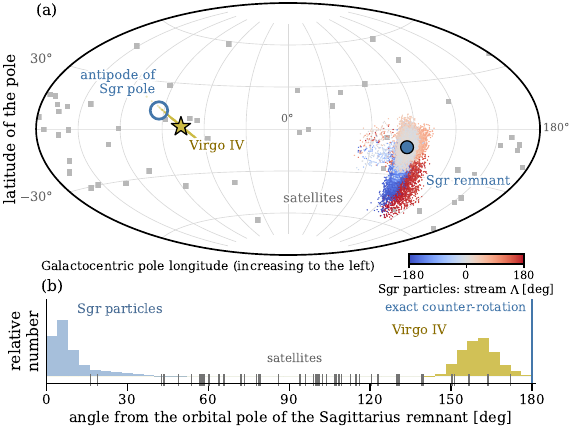}
\caption{\obj\ and Sagittarius orbit in nearly opposite directions. Their orbital poles are separated by \IoAng$^\circ$. (a) Orbital-pole directions (the direction of each orbit's angular momentum, not a position on the sky) in Galactocentric coordinates (Aitoff projection): star particles of the \citet{vasiliev2021} Sagittarius model, colored by stream longitude $\Lambda$ (trailing arm $\Lambda<0$, leading arm $\Lambda>0$). The blue circle marks the Sagittarius remnant's pole; the open circle marks its antipode, the direction of exact counter-rotation.
The pole of \obj\ lies \IoAntiOff$^\circ$ from this antipode (star; yellow points: orbit realizations).
Gray squares show Milky Way and LMC satellites other than Sagittarius with full phase-space data in the Local Volume Database \citep{pace2025}. (b) Angle between each orbital pole and that of the Sagittarius remnant, as normalized histograms for the particles (light blue) and the orbit realizations of \obj\ (yellow), and for the satellites (gray ticks). The Sagittarius and \obj\ distributions do not overlap. Poles of \obj\ and the satellites use their measured phase-space coordinates in the adopted Galactocentric frame; those of the Sagittarius remnant and particles come from the simulation. Energies and angular momenta are compared in Appendix~\ref{app:integrals} and Figure~\ref{fig:orbit}.}\label{fig:polemain}
\end{figure}

\subsection{Connection to Sagittarius}\label{sec:sgr}
\obj\ lies near the Sagittarius leading arm's center on the sky and \CaDoff\ kpc farther away, consistent within \CaDoffSig$\sigma$ given the stream depth and our distance uncertainty.
The \PDrOneSgrN\ proper-motion-selected Sagittarius stars in DESI DR1 at 1$^\circ$--4$^\circ$ from \obj\ have median heliocentric velocity $+$\PDrOneSgrVMedian\,\kms, \DvSgr\,\kms\ below \obj's \Vsys\,\kms.
The proper motion of \obj\ differs from \citet{vasiliev2021} stream members by \PmSepSgr\,\masyr\ (\PmSepSgrKms\,\kms\ at its distance).
The member giants of \obj\ are also \DFehSgr\ dex more metal-poor than the stream; only \SgrFehLowPct\% of stream giants are as metal-poor as the \obj\ mean.

The \citet{vasiliev2021} model agrees: none of its \VtwoOneN\ stream particles within 3$^\circ$ of \obj\ and at 40--75 kpc has velocity above $+$\VtwoOneVmax\,\kms\ or proper motion within 0.3\,\masyr\ of \obj.
These kinematic offsets exclude a local stream clump and the modeled debris.

Integrating 1,000 orbit realizations with \texttt{Agama} \citep{vasiliev2019agama} in the time-dependent Milky Way--LMC potential of \citet{vasiliev2021} gives pericenter \PeriV\ kpc and apocenter \ApoV\ kpc.
The orbit is nearly coplanar with Sagittarius but counter-rotates: its angular-momentum vector is \IoAng$^\circ$ from the remnant's and \IoAngStream$^\circ$ from nearby modeled stream particles (Figure~\ref{fig:polemain}).

Counter-rotation also strongly disfavors an origin in debris stripped earlier than the modeled stream.
In the model's past 3 Gyr, the remnant's pole stays within \PwRemMax$^\circ$ of its present direction; particles stripped during this interval have present-day poles within \PwPartMax$^\circ$ of the remnant's (Appendix~\ref{app:integrals}).

\section{The Nature of Virgo IV}\label{sec:nature}

\begin{figure*}[!ht]
\centering
\includegraphics[width=\textwidth]{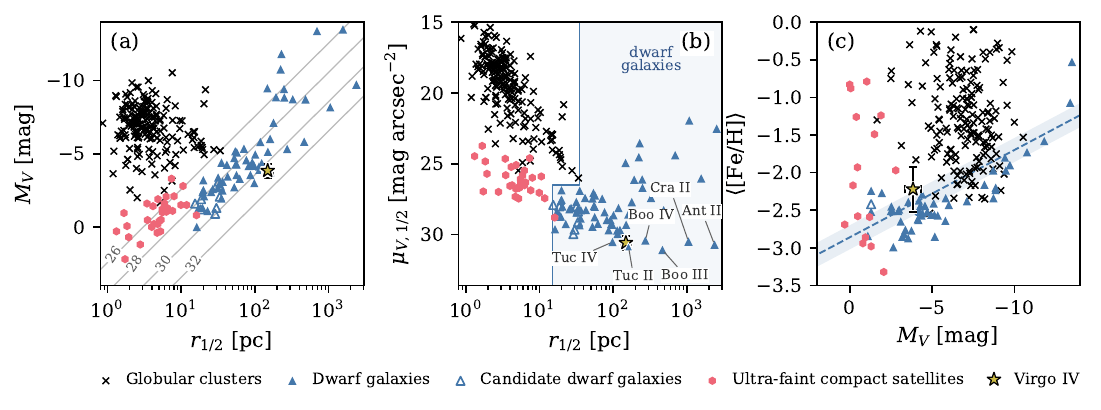}
\caption{\obj\ has the size, metallicity, and surface brightness of a diffuse
dwarf galaxy. We classify comparison satellites from the Local Volume Database \citep[release \LvdbRelease;][]{pace2025} using the scheme of \citet{cerny2026a,cerny2026b}.
Panels (a) and (b) include \NClsGcSize\ globular clusters,
\NClsDwarfSize\ dwarf galaxies, \NClsCandSize\ dwarf-galaxy
candidates, and \NClsUfcsSize\ ultra-faint compact satellites
with measured sizes and luminosities.
The LMC and SMC lie outside the plotted range of panels (a)
and (c), and the most compact clusters are outside that of all panels.
(a) Absolute magnitude against circularized half-light radius.
Lines indicate constant mean surface brightness within \rh\
of 26, 28, 30, and 32\,mag\,arcsec$^{-2}$.
(b) Mean surface brightness within \rh\ against \rh.
The shaded region marks the size and surface-brightness
regimes dominated by spectroscopically confirmed or likely
dwarf galaxies \citep{cerny2026b}:
$\rh>35$ pc, or $15<\rh<35$ pc and $\mu_V>26.5$.
Labels identify the \NDwarfMoreDiffuse\ dwarfs nominally more
diffuse than \obj, together with Tucana~IV, Crater~II, and
Bo\"otes~IV, which have comparable surface brightness
(abbreviated names in the panel).
Error bars on \obj\ are 16th--84th percentiles; in (a) and (b)
its \rh\ uncertainty is smaller than the symbol.
(c) Mean spectroscopic \feh\ against absolute magnitude,
with the dwarf-galaxy luminosity--metallicity relation and its
rms scatter \citep[Equation~3]{kirby2013}.}
\label{fig:sizelum}
\end{figure*}

\subsection{Comparison with known satellites}\label{sec:compknown}

With a mean surface brightness within \rh\ of
$\mu_V=$ \MuV\ mag\,arcsec$^{-2}$, \obj\ is among the
lowest-surface-brightness Milky Way satellites
(Figure~\ref{fig:sizelum}). Using the nominal catalog values, only Bo\"otes~III,
Tucana~II, and Antlia~II are more diffuse, while Tucana~IV,
Crater~II, and Bo\"otes~IV have comparable surface brightness.
Bo\"otes~III, Antlia~II, and Crater~II show evidence of tidal
disruption \citep{ji2021,li2026bootes,limberg2026,atzberger2026}.
Tucana~II is a close analog in luminosity, size, and distance
($M_V = $ \TucMV, $\rh = $ \TucRh\ pc,
$D = $ \TucD\ kpc; \citealt{pace2025}).

The half-light radius of \obj\ is \GcBigRatio\ times that of \GcBigName, the largest globular cluster within 1 mag of \obj\ in the comparison sample (Figure~\ref{fig:sizelum}; \citealt{pace2025}).
Its radius also exceeds 35 pc, above which all spectroscopically characterized Milky Way satellites in the sample of \citet{cerny2026b} are dwarf galaxies. The large size and low surface brightness favor a dwarf-galaxy
interpretation.

\subsection{Velocity dispersion}\label{sec:sigv}

The spatial-prior model's \NGiantVelW\ giants and \NMemBhb\ BHB stars give $\sigv=$ \SigVPostPm\,\kms\ for a uniform prior over 0--30\,\kms\ (\S\ref{sec:members}; Appendix~\ref{app:sigv}).

With the adopted errors, the data favor a nonzero dispersion at \SigVNullSig$\sigma$ (one-sided).
In \SnN\ conditional simulations with $\sigv=0$, \SigVNullPct\% yield a likelihood-ratio statistic at least as large as observed (Appendix~\ref{app:sigvchk}).
The most metal-poor giant has $p_{\rm mem}>0.999$ even for $\sigv=0$.
Omitting it as a sensitivity test weakens the evidence for a nonzero dispersion ($p=0.12$), as do additional per-star velocity offsets (Appendices~\ref{app:sigvsys} and \ref{app:sigvchk}).
Undetected binaries could also inflate the dispersion.

Of \AnaN\ dwarf galaxies within 1 mag and a factor of two in size of \obj, \AnaNres\ have measured dispersions of \AnaSigMin--\AnaSigMax\,\kms\ \citep{pace2025}.
Their median, \AnaSigMed\,\kms, is close to \obj's posterior median of \SigVPostMed\,\kms.

Assuming dynamical equilibrium, the dispersion implies $M_{1/2}=$ \MhalfMed\,$\times10^6\,M_\odot$ within the deprojected half-light radius of \RhDeprojPc\ pc \citep{wolf2010} and $(M/L_V)_{1/2}=$ \MLhalfMed\,$M_\odot/L_{V,\odot}$, propagating size and luminosity uncertainties (Appendix~\ref{app:sigvsys}).

\subsection{Metallicity}\label{sec:feh}
The member giants have mean $\feh = $ \Feh\ (uncertainty on the
mean), consistent with the
value of \KirbyPred\ predicted by the dwarf-galaxy
luminosity--metallicity relation at the luminosity of \obj\
\citep[Figure~\ref{fig:sizelum}c;][]{kirby2013}. The two likely RR Lyrae
members ($p_{\rm RR}>0.5$) that appear in the \citet{li2023} catalog have light-curve metallicities with a weighted mean of
\LiFehMem\ $\pm$ \LiFehMemErr, consistent with the giants and
independent of the spectra.

An intrinsic spread in iron abundance supports a dwarf-galaxy
classification, since most globular clusters show little
internal spread in iron \citep{willman2012}. The \texttt{rvspecfit} metallicities of the \NGiantVelW\ giants give a
dispersion of $\sigfeh = $ \SigFehPostMed\ dex (posterior median; 95\% interval:
\SigFehPostLo--\SigFehPostHi\ dex; maximum likelihood \SigFehHat\ dex), typical of faint dwarf galaxies \citep{simon2019}. The maximum-likelihood dispersion also exceeds the largest of \RvsDrawN\ S/N-matched samples of globular-cluster
giants (\RvsDrawMax\ dex; Appendix~\ref{app:gcctl}). The spread does not rest on one star: in a profile-likelihood fit
with membership held fixed (Appendix~\ref{app:fehrvs}), omitting any one or two giants leaves a one-sided 95\% lower bound of at least \FehPairOmitLo\ dex.

Calcium-triplet metallicities measured in the same spectra also favor a spread. The six giants with calcium-triplet measurements (Appendix~\ref{app:feh}) give a maximum-likelihood dispersion of \FehCatSpread\ dex, with a one-sided 95\% lower bound of
\FehCatSpreadLo\ dex. This estimate is less robust to omitting individual stars: the spread is consistent with zero
when the giant with the highest triplet metallicity is omitted (Table~\ref{tab:members}; Figure~\ref{fig:fehstars};
Appendix~\ref{app:feh}).

The size of the spread is less certain. It depends mainly on the most metal-poor giant, whose \texttt{rvspecfit}
metallicity is lower than all published cluster means listed for either control sample (Table~\ref{tab:gccontrols}).
In this regime, even the corrected DESI DR1 metallicities differ from reference values by about 0.2 dex (\citealt{koposov2026}; Appendix~\ref{app:fehrvs}). Without
this giant, the maximum-likelihood dispersion is \SigFehDropPoor\ dex, with a one-sided 95\% lower bound of
\SigFehDropPoorLo\ dex. This bound remains positive with an additional 0.10 dex per-star systematic uncertainty
even when we recalibrate the measurement errors using metal-poor giants (Appendix~\ref{app:fehrvs}).

\subsection{Tidal constraints}\label{sec:tides}

At the median pericenter of \TdPeri\ kpc, the stellar mass alone (\Mstar\,$M_\odot$) gives a Jacobi (tidal) radius of only $r_J=\TdRjStars\,\rh$ in the adopted potential.
Reaching $r_J=\rh$ requires a bound mass of order \TdMrh\,$M_\odot$, about \TdMrhOverMstar\ times the stellar mass but well below the equilibrium $M_{1/2}$ (\S\ref{sec:sigv}).
A purely stellar system of this size on this orbit would likely be disrupted, with escaping stars drawn out along the orbit.
Its nearly round appearance would therefore be short-lived (Appendix~\ref{app:tides}), whereas a system with substantial bound dark matter can survive on this orbit.

We find no excess of DESI metal-poor giants and BHB stars consistent with the orbit, either 1$^\circ$--3$^\circ$ from \obj\ or along its predicted trailing track, relative to displaced control tracks (Appendix~\ref{app:debris}). Because DESI samples
this region very unevenly, this null result does not exclude tidal debris.

\section{Conclusions}\label{sec:conc}

We combine Legacy Surveys DR11 imaging, \gaia\ DR4 astrometry,
RR Lyrae distances, and DESI spectroscopy to characterize
\obj, an old, metal-poor, diffuse Milky Way satellite
distinct from the Sagittarius leading arm with which it
overlaps. Our principal findings are:

\begin{enumerate}
\item The concentration of main-sequence turnoff and RR Lyrae stars lies at $D=$ \Dkpc\ kpc, with circularized half-light radius $\rh=$ \RhPc\ pc, $M_V=$ \MV, and mean surface brightness within \rh\ of $\mu_V=$ \MuV\ mag\,arcsec$^{-2}$, among the lowest known for Milky Way satellites. BHB distances agree with the RR Lyrae estimate (Table~\ref{tab:dist}).

\item Stars selected by DESI velocities and \gaia\ proper motions without a spatial prior coincide with the photometric overdensity.
Eleven of \SpN\ lie within twice the half-light semi-major axis.
None of \AnANcen\ Sagittarius control positions shows a comparable association (\S\ref{sec:assoc}).

\item The systemic velocity exceeds the median of nearby Sagittarius stars in DESI DR1 by \DvSgr\,\kms.
The velocity and proper-motion offsets exclude an association with the observed and modeled stream.
\obj\ counter-rotates relative to Sagittarius, with their orbital poles \IoAng$^\circ$ apart, strongly disfavoring an origin in debris stripped earlier (Figures~\ref{fig:kinassoc} and \ref{fig:polemain}).

\item The \NVelMemW\ velocity members give $\sigv=$ \SigVPostPm\,\kms, consistent with dwarfs of similar luminosity and size. The evidence for a nonzero dispersion (\SigVNullSig$\sigma$) is sensitive to individual velocities and the adopted errors (\S\ref{sec:sigv}).

\item The member giants have mean $\feh=$ \Feh\ and a metallicity dispersion of \SigFehPostMed\ dex from \texttt{rvspecfit} (95\% credible interval \SigFehPostLo--\SigFehPostHi\ dex).
With membership fixed, the spread persists at 95\% confidence when any one or two giants are omitted.
Omitting the most metal-poor giant reduces the maximum-likelihood dispersion from \SigFehHat\ to \SigFehDropPoor\ dex.
Calcium-triplet measurements also support a spread (\S\ref{sec:feh}).

\item The large size, low surface brightness, kinematics, and metallicities together identify \obj\ as a dwarf galaxy. Its stellar mass alone gives a tidal radius smaller than its half-light radius on the inferred orbit. In dynamical equilibrium, its dispersion implies
a mass-to-light ratio within the half-light radius of order
\MLhalfOrder\,$M_\odot/L_{V,\odot}$; tides or unresolved binaries could affect this inference (\S\ref{sec:nature}).
\end{enumerate}

Imaging searches for Milky Way satellites become increasingly
incomplete at low surface brightness \citep{tan2026census}.
\obj\ illustrates a different challenge near dense streams:
it exceeded the imaging search threshold, yet required
kinematics to distinguish a satellite from stream structure. Wide-field
spectroscopy such as DESI's can make this
distinction, including for the fainter candidates expected from
the Vera C. Rubin Observatory's LSST \citep{ivezic2019}.

Velocities of more member giants with repeat epochs would constrain the dispersion, identify binaries, and reduce dependence on individual stars (\S\ref{sec:sigv}). Higher-S/N spectra would test the most metal-poor giant's metallicity; additional giants would constrain the spread. Deeper imaging would test for tidal distortion and help
assess whether an equilibrium mass estimate is appropriate.

\section*{Data availability}
Machine-readable versions of the distance table
(Table~\ref{tab:dist}), RR Lyrae table (Table~\ref{tab:rrl}),
member table (Table~\ref{tab:members}), and per-cluster
control-sample summaries (Table~\ref{tab:gccontrols}) accompany this
paper. The member table includes \gaia\ DR3 identifiers,
coordinates, photometry, velocities, \feh, $T_{\rm eff}$,
$\log g$, S/N, calcium-triplet measurements, and membership
probabilities. The public inputs are the DESI Legacy Imaging Surveys DR11
(\url{https://www.legacysurvey.org}), \gaia\ DR3 (doi:10.5270/esa-qa4lep3), \gaia\ DR4 (\url{https://gea.esac.esa.int/archive/}), DESI DR1 (\url{https://data.desi.lbl.gov}),
the RR Lyrae catalogs of \citet{li2023}, \citet{sesar2017} (Pan-STARRS1), and \citet{huang2022} (ZTF), available through VizieR
(catalogs J/ApJ/944/88, J/AJ/153/204, and J/MNRAS/510/3575, respectively;
\url{https://vizier.cds.unistra.fr/}), and the
\citet{vasiliev2021} simulation data and Sagittarius member catalog (doi:10.5281/zenodo.4300977 and doi:10.5281/zenodo.4038137).
We also use the Local Volume Database, release \LvdbRelease\ \citep{pace2025}
(\url{https://github.com/apace7/local_volume_database}), and the
\citet{sfd1998} reddening maps accessed through IRSA's dust service
(\url{https://irsa.ipac.caltech.edu/applications/DUST/}). The DESI spectra of \RelDrOneN\ of the \RelMemN\ stars in
Table~\ref{tab:members} are public in DESI DR1; the remaining spectra used in this work will be available in future DESI data releases.
The analysis code will be made public upon publication (\url{https://github.com/rhw/virgo4}), subject to the DESI data policy.

\begin{acknowledgments}
\input{ack_local}

GEM acknowledges support from the Dutch Research Council (NWO) through the Veni grant VI.Veni.252.355.

\input{ack_desi}

This work has made use of data from the European Space Agency (ESA) mission \gaia\ (\url{https://www.cosmos.esa.int/gaia}),
processed by the \gaia\ Data Processing and Analysis Consortium (DPAC,
\url{https://www.cosmos.esa.int/web/gaia/dpac/consortium}). Funding for the DPAC has been provided by national
institutions, in particular the institutions participating in the \gaia\ Multilateral Agreement.

The Pan-STARRS1 Surveys (PS1) and the PS1 public science archive have been made possible through contributions by the Institute for Astronomy, the University of Hawaii, the Pan-STARRS Project Office, the Max-Planck Society and its participating institutes, the Max Planck Institute for Astronomy, Heidelberg and the Max Planck Institute for Extraterrestrial Physics, Garching, The Johns Hopkins University, Durham University, the University of Edinburgh, the Queen's University Belfast, the Harvard-Smithsonian Center for Astrophysics, the Las Cumbres Observatory Global Telescope Network Incorporated, the National Central University of Taiwan, the Space Telescope Science Institute, the National Aeronautics and Space Administration under Grant No. NNX08AR22G issued through the Planetary Science Division of the NASA Science Mission Directorate, the National Science Foundation Grant No. AST-1238877, the University of Maryland, Eotvos Lorand University (ELTE), the Los Alamos National Laboratory, and the Gordon and Betty Moore Foundation.

ZTF is supported by the National Science Foundation under Grant No. AST-1440341 and a collaboration including Caltech, IPAC, the Weizmann Institute for Science, the Oskar Klein Center at Stockholm University, the University of Maryland, the University of Washington, Deutsches Elektronen-Synchrotron and Humboldt University, Los Alamos National Laboratories, the TANGO Consortium of Taiwan, the University of Wisconsin at Milwaukee, and Lawrence Berkeley National Laboratories. Operations are conducted by COO, IPAC, and UW.

This research has made use of the VizieR catalogue access tool, CDS, Strasbourg Astronomical Observatory, France (doi:10.26093/cds/vizier; \citealt{ochsenbein2000}).
This research has made use of the NASA/IPAC Infrared Science Archive, which is funded by the National Aeronautics and Space Administration and operated by the California Institute of Technology.

AI tools (including Claude Opus 5.5, Fable 5.1, Fable 5.2, and ChatGPT versions 5.6 and 6) assisted with software development and review, figure generation, and editorial review under author supervision. The authors extensively validated the analyses and take responsibility for the final manuscript.
\end{acknowledgments}

\facilities{Mayall (DESI), Blanco (DECam), Gaia, PS1, PO:1.2m (ZTF), IRSA}
\software{Agama \citep{vasiliev2019agama}, astropy \citep{astropy2022}, emcee \citep{emcee}, fitsio (\url{https://github.com/esheldon/fitsio}), gala
\citep{pricewhelan2017}, galstreams \citep{mateu2023}, healpy \citep{gorski2005,zonca2019}, matplotlib \citep{matplotlib}, numpy \citep{numpy}, pandas \citep{mckinney2010,pandas},
PyArrow (\url{https://arrow.apache.org/docs/python/}), Redrock \citep{redrock}, rvspecfit \citep{koposov2019}, SciPy \citep{scipy2020}, ugali \citep{bechtol2015}}

\appendix
\makeatletter\@addtoreset{equation}{section}\makeatother

\section{Photometric selection and distance}\label{app:photdist}
\subsection{Imaging selection and robustness}\label{app:imaging}
The structural fit (\S\ref{sec:structure}) models the counts of stars in 1$'$ by 1$'$ cells. It uses the DR11
point-source sample defined in \S\ref{sec:data}, restricted to $22<g_0<23.8$ and to within 55$'$ of \obj. This
radius lies inside the 60$'$ boundary of the extracted sample, so that no cell is truncated at the edge when we
estimate its coverage (below). We retain stars within the search isochrone mask, the color range around the PARSEC
search isochrones (ages 10 and 12 Gyr; $Z=0.0001$ and 0.0002) given by an error allowance
$2\sqrt{\sigma_{g-r}^2+(0.10\,{\rm mag})^2}$, where $\sigma_{g-r}$
is the photometric color error. The 0.10 mag term allows for
differences between the models and observed stellar colors.
We set the faint limit at $g_0=23.8$, \CmpMargin--\CmpMarginIn\ mag brighter than the local
dereddened $5\sigma$ depth, because counts of fainter stars vary with local depth. These cuts leave \NstarsFit\ stars.

The observed turnoff is \IsoOffV\ mag redder in $(g-r)_0$ than the PARSEC search isochrones, from a color
shift fitted to the excess. We find similar shifts in metal-poor globular clusters
and dwarf galaxies elsewhere in DR11. The 13.5 Gyr, $\feh=-2.2$, $[\alpha/{\rm Fe}]=+0.4$ Dartmouth isochrone of
Figure~\ref{fig:discovery} matches these colors better and lies within the mask.
Centering the selection on the observed sequence instead, by
shifting the mask \IsoOffV\ mag redward or by building it
from the Dartmouth isochrone at the RR Lyrae distance, changes
$a_h$ by at most \SmtDahMax$'$ and the ellipticity, position
angle, and center by much less than their uncertainties.

For each 1$'$ cell, we estimate the unmasked area fraction
from the fraction of catalog sources that pass the imaging-mask
cuts. We keep cells with estimated coverage greater than
50\% and multiply their expected counts by this coverage fraction.

We use log-uniform priors on the background and central
Plummer surface densities, each between 0.01 and
100 stars arcmin$^{-2}$. Widening both ranges to
$10^{-8}$--$10^6$ stars arcmin$^{-2}$ has no measurable
effect on the inferred structural parameters.

To test sensitivity to smooth background variations, we replace the linear background with a quadratic surface or
add a straight band to represent stream structure; to test sensitivity to depth, we restrict the sample to
$g_0<23.3$ or 23.0. A Plummer component remains preferred in each test. Extending the bright limit from $g_0=22$ to 17.5 gives $a_h=$ \WinBrA$'$ and $\rh=$ \WinBrRh\ pc, consistent with the adopted fit.

To test whether noise can produce the apparent elongation, we inject round systems with the same size and
star count near \obj\ and refit them by maximum likelihood in a 25$'$ window. In this window, \obj\ has
$\epsilon=\ElVfour$; \ElFracGe\% of the \ElNinj\ injected systems have fitted ellipticities at least this large.
The adopted fit's $\epsilon=$ \Ell\ is therefore consistent with a round system.

The luminosity estimate uses an equal-weight mixture of
the four PARSEC populations described above (two ages and two metallicities), with a
\citet{chabrier2003} initial mass function. For each population, we transform the isochrone
magnitudes using $V = g - 0.59(g-r) - 0.01$
\citep{jester2005} and sum the IMF-weighted fluxes.

To test the richness-based luminosity, we apply the same measurement to DR11 imaging of \MVCalN\ known dwarf
galaxies and candidates with published absolute magnitudes in the Local Volume Database \citep{pace2025}, and compare
our values with the published ones (\S\ref{sec:sizelum}). These calibration systems span $M_V=$ \MVCalMvBright\ to
\MVCalMvFaint\ and distances of \MVCalDLo--\MVCalDHi\ kpc. Our values scatter about the published ones by
\MVCalScat\ mag. To judge whether this is as large as expected, we simulate the residuals for these systems, each at
its own richness and distance, including the published apparent-magnitude uncertainties, stochastic sampling of the
luminosity function, and counting noise in our fits. The simulated residuals have a scatter of \MVCalExpMed\ mag
(16th--84th percentiles: \MVCalExpLo--\MVCalExpHi\ mag).

Our \MVCalScat\ mag scatter is comparable to the differences among published analyses: discovery-era measurements
\citep{martin2008,bechtol2015,koposov2015,drlicawagner2015}
differ from the Local Volume Database values with a
scatter of \MVLitPairScat\ mag (\MVLitPairN\ comparisons
across \MVLitPairNsys\ calibration systems).

As an alternative to the \texttt{ugali} richness estimate, we convert the fitted Plummer star count to a luminosity
using the same population mixture and its luminosity function. This gives $M_V=$ \MVCount, \MVCountDelta\ mag
brighter than the richness-based value; the difference is comparable to the \MVCalScat\ mag calibration scatter and
within the combined uncertainties of the two estimates (\S\ref{sec:sizelum}).

\subsection{RR Lyrae distance model}\label{app:distance}

\begin{figure}[t]
\centering
\includegraphics[width=0.5\textwidth]{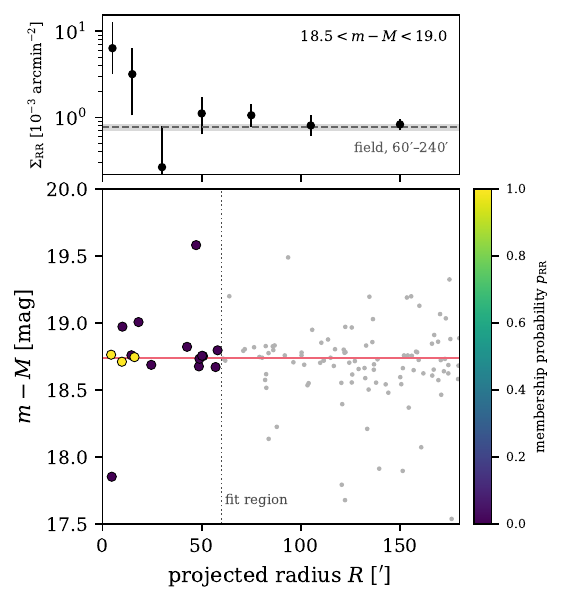}
\caption{\gaia\ RR Lyrae stars at the distance of \obj\ are concentrated toward its center.
Top: surface density of stars with
$18.5<m-M<19.0$ in radial bins, with Poisson errors; the dashed line and gray band show the mean density of the same
stars at 60$'$--240$'$ and its Poisson uncertainty.
Bottom: distance modulus from the adopted relation (\citealt{muraveva2018}; Table~\ref{tab:dist})
against projected distance from the center of \obj\ for RR Lyrae stars within 180$'$ that lie in the displayed
distance-modulus range. Stars inside the 60$'$ fit region
are colored by their membership probability $p_{\rm RR}$ in the RR Lyrae distance model; stars at 60$'$--180$'$ (gray)
belong to the 60$'$--240$'$ field sample used for the field distance and proper-motion distributions. The solid line marks the adopted $m-M$. }
\label{fig:rrldm}
\end{figure}

We fit all \RrlMixNfit\ \gaia\ RR Lyrae stars within 60$'$
with a mixture model to infer the distance
(Table~\ref{tab:rrl}). The RR Lyrae populations of \obj\ and Sagittarius overlap
in distance modulus, so spatial concentration helps
identify members (Figure~\ref{fig:rrldm}). Individual distance moduli are
calculated as described in \S\ref{sec:distance}.

\begin{deluxetable}{lcccc}
\tabletypesize{\scriptsize}
\tablewidth{0pt}
\tablecaption{Distance estimates for \obj\label{tab:dist}}
\tablehead{\colhead{Relation} & \colhead{Tracer} & \colhead{$m-M$} & \colhead{Stat.} & \colhead{$N$}}
\startdata
\input{tables/distances}
\enddata
\tablecomments{Statistical errors only; $N$ is the posterior median of the expected member count for the RR Lyrae mixtures,
or the number of stars for the BHB estimate. $^a$\citet{muraveva2018} at $\feh = $ \FehRrl, systematic \DmSys\ mag. $^b$\citet{garofalo2022}, restricted to
$0.3 < G_{\rm BP} - G_{\rm RP} < 1.0$ because the intensity-averaged BP and RP magnitudes are unreliable for some stars
at $G \approx 19.5$; \DmPwzMixN\ of the RR Lyrae stars within 240$'$ pass this cut. $^c$\citet{li2023} catalog distances from each
star's period-and-light-curve metallicity. $^d$\citet{sesar2017}, from independent Pan-STARRS1 light curves.
$^e$\citet{bystrom2025} Equation~6 with DR11 colors; systematic \DmBhbSys\ mag. The RR Lyrae estimates share stars and are statistically correlated. A machine-readable version of this table is available.}
\end{deluxetable}

\begin{deluxetable}{rccccccccc}
\tabletypesize{\scriptsize}
\tabcolsep=2.2pt
\tablewidth{0pt}
\tablecaption{\gaia\ DR3 RR Lyrae stars in the RR Lyrae distance model\label{tab:rrl}}
\tablehead{\colhead{No.} & \colhead{$R_{\rm ell}$} & \colhead{Type} & \colhead{$P$} & \colhead{$\langle G\rangle$} &
\multicolumn{4}{c}{$(m-M)$ [mag]} & \colhead{$p_{\rm RR}$}\\
\colhead{} & \colhead{[$'$]} & \colhead{} & \colhead{[d]} & \colhead{[mag]} & \colhead{LZ} & \colhead{PWZ} & \colhead{L23} &
\colhead{PS1} & \colhead{}}
\startdata
\input{tables/rrl}
\enddata
\tablecomments{$P$: fundamental (RRab) or first-overtone (RRc) period, \gaia\ DR3. $\langle G\rangle$:
observed SOS intensity-averaged $G$, before extinction correction. LZ: \citet{muraveva2018} at
$\feh = $ \FehRrl\ (adopted); PWZ: \citet{garofalo2022}, where $0.3 < G_{\rm BP} - G_{\rm RP} < 1.0$; L23: the
\citet{li2023} catalog; PS1: \citet{sesar2017}, RRab only. $p_{\rm RR}$: membership in the RR Lyrae distance model (position, distance,
proper motion, and velocity; not the $p_{\rm mem}$ of Table~\ref{tab:members}); $^\dagger$:
the star has a DESI velocity. \RrlTabFourBR\ and \RrlTabFourAR\ are Nos.~\RrlTabFourBNo\ and \RrlTabFourANo\ in
Table~\ref{tab:members}. \RrlOutNo\ is absent from Table~\ref{tab:members} because its proper motion lies
\RrlOutPmSig$\sigma$ from the systemic value. \gaia\ source identifiers, amplitudes, epochs, proper-motion offsets, and DESI DR1 coverage are in
the machine-readable table. $R_{\rm ell}$ is elliptical; the 20$'$ aperture and 60$'$
fit region of \S\ref{sec:distance} are circular.}
\end{deluxetable}

For star $i$, $\boldsymbol{x}_i$ comprises its position, distance modulus, proper motion, and, where available,
DESI velocity. The likelihood is a Poisson mixture,
\begin{equation}
 \mathcal{L}_{\rm RR}=e^{-(N_m+N_f)}
 \prod_i\left[N_m\,p_m(\boldsymbol{x}_i)+N_f\,p_f(\boldsymbol{x}_i)\right],
\end{equation}
where $N_m$ and $N_f$ are the expected member and field counts
within the fit region, and $p_m$ and $p_f$ are the normalized member and field densities of
$\boldsymbol{x}_i$.

Members follow the photometric elliptical Plummer profile, normalized within the
circular fit region. Their distance moduli follow a Gaussian
with mean $\mu_{\rm DM}$ and variance
$\sigma_{\rm DM}^2+\epsilon_{{\rm DM},i}^2$.
For the adopted luminosity--metallicity relation, we use
$\epsilon_{{\rm DM},i}=0.03$ mag for each star to represent
uncertainty in its mean magnitude and extinction correction.
Shared calibration uncertainties enter the final distance
uncertainty separately.
The field is spatially uniform within the fit region. Its distance
and proper-motion distributions are separate kernel density
estimates from RR Lyrae stars at 60$'$--240$'$.
The member proper-motion mean is fixed to the systemic proper motion of the spatial-prior model (\S\ref{sec:members}); its
uncertainty and a \PmFloor\,\masyr\ allowance for large-scale
\gaia\ DR4 systematics \citep{hernandez2026} are added
in quadrature to each star's errors. The allowance is the larger of the two components (\QsoSysRa\ and
\QsoSysDec\,$\mu$as\,yr$^{-1}$) of the scatter in mean proper motion among \QsoNdisk\ disks of $1^\circ$ radius around
\obj, measured from \QsoN\ \gaia-CRF4 quasars (the quasars that define the \gaia\ DR4 reference frame; \citealt{gaiacrf4}). It exceeds the reference-frame offsets of at most 7\,$\mu$as\,yr$^{-1}$ that \citet{delpino2026} measure around Local Group dwarf galaxies.

DESI velocities, mostly single-epoch, are available for \RrlVelN\ of these stars. Their
member likelihood is centered on the systemic velocity and includes the measurement error, the systemic-velocity
uncertainty, the intrinsic dispersion, a \VelZp\,\kms\ zero-point allowance, and a random-phase pulsation term of
\SigPulsAb\,\kms\ for RRab and \SigPulsC\,\kms\ for RRc stars \citep{medina2026}.
We conservatively apply the full pulsation allowance to each star's combined
velocity, without reducing it for multiple exposures.
The field velocity distribution comes from RR Lyrae stars at 60$'$--180$'$. Stars without
velocities contribute the other terms only.

The free parameters are $N_m$, $N_f$, $\mu_{\rm DM}$,
and $\sigma_{\rm DM}$. We use priors uniform in $N_m$ and $N_f$ over
$e^{-3}<N_m<e^5$ and $e^{-3}<N_f<e^6$, and uniform priors over
$17.5<\mu_{\rm DM}<20.0$ mag and
$\SdmPriLo<\sigma_{\rm DM}<\SdmPriHi$ mag.
Well inside their bounds, the count priors are equivalent to a
uniform prior on the member fraction $N_m/(N_m+N_f)$ with a prior
on the total proportional to $N_m+N_f$.
The fitted intrinsic scatter is \SdmFit\ mag
(16th--84th percentiles: \SdmFitLo--\SdmFitHi);
it includes stellar luminosity scatter as well as any
physical depth.

Omitting proper motions or velocities, varying the
pulsation allowance, or changing the field-velocity model
gives distance moduli of \DmTestLo--\DmTestHi\ mag,
within the \DmStat\ mag statistical uncertainty of the adopted value. Varying the radial and
along-stream extent of the field sample changes $m-M$
by at most \RrlSensMax\ mag.

The \NMemRrl\ RR Lyrae members of the spatial-prior model are among the \RrlMixNhalfW\ stars with $p_{\rm RR}>0.5$
in the RR Lyrae distance model. The third, \RrlOutNo\ (Table~\ref{tab:rrl}), is not a spatial-prior member because its
proper motion lies \RrlOutPmSig$\sigma$ from the systemic value. Its position and distance modulus strongly favor
membership in the RR Lyrae model, with $p_{\rm RR}>0.99$ even without its DESI velocity.
Excluding \RrlOutNo\ from the member component shifts
$m-M$ by only \RrlNoRfourShift\ mag, although the
statistical uncertainty increases from \DmStat\ to
\RrlNoRfourStat\ mag.

The shared systematic uncertainty of \DmSys\ mag combines
the zero point and slope of the luminosity relation,
the uncertainty in the giants' mean metallicity, and the
extinction scale. We add it in quadrature to the
statistical distance uncertainty rather than to each
star's measurement error.

Adopting the \gaia\ EDR3 update of the $M_G$ relation \citep[their Equation 19]{garofalo2022} would increase $m-M$ by
\DmGaroLZ\ mag, within the systematic uncertainty. The period--Wesenheit--metallicity relation of \citet{garofalo2022}
and the Pan-STARRS1 period--luminosity relation of \citet{sesar2017} agree with the adopted distance within their
statistical uncertainties. Each fit uses the stars covered by its catalog (Tables~\ref{tab:dist} and \ref{tab:rrl}).

Other surveys support the classifications of the three likely
RR Lyrae members. Pan-STARRS1 classifies all three as RR Lyrae
stars with periods consistent with \gaia\ \citep{sesar2017},
including \RrlClsLowNo, which has a low \gaia\ DR3 classifier score but is an RRab star with the same period in the
\gaia\ DR4 RR Lyrae catalog. ZTF classifies the other two as RR Lyrae stars \citep{huang2022}. The \gaia\ DR4 RR Lyrae catalog \citep{clementini2026} gives the same classifications and periods for all three, and intensity-averaged $G$ magnitudes within \RrlDrFourDG\ mag of the DR3 values.

The \NMemBhb\ blue horizontal-branch members provide a separate
distance check. They appear in the DESI DR1 BHB catalog
\citep{bystrom2025}, whose color--absolute-magnitude relation
gives $m-M=\DmBhb\pm\DmBhbErr$ mag with DR11 colors.
We include the relation's \DmBhbSys\ mag median offset on globular
clusters as a systematic uncertainty. The BHB estimate agrees
with the adopted RR Lyrae distance within their uncertainties.

\section{Spectroscopic membership and spatial association}\label{app:membership}
\subsection{Sample and member catalog}\label{app:members}
\label{app:model}
We use DESI exposures whose \texttt{rvspecfit} fits have \texttt{RVS\_WARN}\,$=0$, the \texttt{SUCCESS} flag set, and velocity errors below 15\,\kms, and that the DESI redshift-fitting pipeline Redrock \citep{redrock} classifies as STAR. One exposure of star No.~\BackupExpNo\ (Table~\ref{tab:members}) that Redrock classifies as a galaxy is kept because inspection shows a stellar spectrum. Per-exposure values are combined as in \S\ref{sec:data}. For member giants, the combined measurements differ from pipeline coadd fits by a median of \CoaddDvMed\,\kms\ and \CoaddDfehMed\ dex.

The membership sample requires $\log g<3.6$ or
$T_{\rm eff}>7000$ K, finite \gaia\ proper motions and a pipeline
metallicity, and, where a parallax is measured,
$\varpi/\sigma_\varpi<3$ and $\varpi<0.3$ mas.
These cuts leave \NFitRegion\ stars within 60$'$. Stars passing
the same cuts at 60$'$--180$'$ define the field distribution.
Apart from the DESI target selection, neither the spatial-prior nor the kinematics-only model applies a
color--magnitude cut or a photometric likelihood.

Table~\ref{tab:members} lists all stars with $p_{\rm mem}>0.5$ or $p_{\rm kin}>0.5$: the \NMemHalf\ members of the
spatial-prior model (\S\ref{sec:members}), all of which also have $p_{\rm kin}>0.5$, and one star selected only by the
kinematics-only model. That star is the outer giant, No.~\OutNo, at elliptical radius \OutRell$'$; it has a proper
motion in \gaia\ DR4 but not in DR3. Its velocity and proper motion are consistent with the group, but its position
gives it a low $p_{\rm mem}$.

\begin{deluxetable*}{rlcccccccccccc}
\tabletypesize{\scriptsize}
\tablewidth{0pt}
\tablecaption{Stars selected by the spatial-prior and kinematics-only models\label{tab:members}\label{tab:types}}
\tablehead{\colhead{No.} & \colhead{\gaia\ DR3} & \colhead{R.A.} & \colhead{Decl.} &
\colhead{$g_0$} & \colhead{$R_{\rm ell}$} & \colhead{$v_{\rm hel}$} & \colhead{\feh} & \colhead{\feh$_{\rm CaT}$} &
\colhead{Type} & \colhead{$N_{\rm exp}$} & \colhead{S/N} & \colhead{$p_{\rm mem}$} & \colhead{$p_{\rm kin}$}\\
\colhead{} & \colhead{source identifier} & \colhead{[deg]} & \colhead{[deg]} & \colhead{[mag]} & \colhead{[$'$]} & \colhead{[\kms]} &
\colhead{} & \colhead{} & \colhead{} & \colhead{} & \colhead{} & \colhead{} & \colhead{}}
\startdata
\input{tables/members_identified}
\enddata
\tablecomments{Stars are numbered in order of increasing $g_0$; the numbers are used in the appendices and in
Figure~\ref{fig:fehstars}. R.A. and Decl. are \gaia\ DR3 positions in the ICRS at epoch 2016.0. Proper motions (in the machine-readable table) are from \gaia\ DR4. $g_0$ is the dereddened DR11 $g$ magnitude; $R_{\rm ell}$ is the elliptical radius from the photometric center;
$N_{\rm exp}$ counts accepted exposures, and
S/N is the sum of their
\texttt{rvspecfit} $r$-arm S/N values per pixel. RGB, BHB, and RRL denote
red giants, blue horizontal-branch stars, and RR Lyrae stars.
Velocities and metallicities are exposure-combined
\texttt{rvspecfit} measurements with the uncertainties of \S\ref{sec:data} and Appendix~\ref{app:feh}.
\feh$_{\rm CaT}$ is the calcium-triplet metallicity of the giants with usable triplet
measurements (Appendix~\ref{app:cat}): the \citet{navabi2026} relation, shifted by \NavZp\ dex to the
globular-cluster scale. Its uncertainty, shown in Figure~\ref{fig:fehstars} and given by component in the machine-readable table,
includes the equivalent-width noise and
the \NavScat\ dex scatter of the relation,
but not the coefficient and distance terms shared by all stars. No.~\CatOmitNo\ has no usable measurement
(\CatOmitWhy).
The RR Lyrae velocities are phase dependent; their tabulated errors do not include the pulsation contribution
used in the RR Lyrae distance model (Appendix~\ref{app:distance}).
The pipeline metallicities of BHB and RR Lyrae stars are listed
for completeness and are not used in either membership model; BHB velocities are used in both, and RR Lyrae
velocities only in the RR Lyrae distance model (Appendix~\ref{app:distance}).
$p_{\rm mem}$ and $p_{\rm kin}$ are membership probabilities in the spatial-prior
and kinematics-only models (Appendix~\ref{app:likelihood}); star No.~\PmemEdgeNo\ has $p_{\rm mem}=\PmemEdgeVal$ (0.90 after rounding), below the $p_{\rm mem}>0.9$ threshold used for the high-probability member count in Table~\ref{tab:props}.
The machine-readable table also provides photometry,
proper motions, atmospheric parameters, measurement errors,
calcium-triplet equivalent widths, $M_G$, and triplet S/N.
DR11 photometry of RR Lyrae stars is not a light-curve mean.}
\end{deluxetable*}

\subsection{Likelihood and priors}\label{app:likelihood}

The spatial-prior model describes the \NFitRegion\ stars within 60$'$ as a mixture of members and field stars. For star $i$
with observables $\boldsymbol{y}_i$, the likelihood is
\begin{equation}
 \mathcal{L}=\prod_i\left[f_i\,C(\boldsymbol{y}_i\mid\boldsymbol{\theta})+(1-f_i)\,B(\boldsymbol{y}_i)\right],
\end{equation}
where $C$ is the member density, $B$ is the field density, and $f_i$ is the probability that star $i$ is a member before
its kinematics and metallicity are considered. The member density is a product of Gaussians,
\begin{equation}
 C=\mathcal{N}(v_i\mid v_0+\Delta v_i,\,\sigv^2+\epsilon_{v,i}^2)\,
   \mathcal{N}(\mu_{\alpha*,i}\mid\mu_{\alpha*,0},\,\epsilon_{\alpha*,i}^2)\,
   \mathcal{N}(\mu_{\delta,i}\mid\mu_{\delta,0},\,\epsilon_{\delta,i}^2)\,
   \mathcal{N}(\feh_i\mid\feh_0,\,\sigfeh^2+\epsilon_{{\rm Fe},i}^2).
\end{equation}
The perspective term $\Delta v_i=\mathbf{V}_{\rm ref}\cdot(\hat{\mathbf n}_i-\hat{\mathbf n}_0)$
projects the fixed heliocentric bulk velocity onto the sightlines to the star and the center.
We construct $\mathbf{V}_{\rm ref}$ using the RR Lyrae distance (56.0 kpc) and the initial fit without
perspective rotation ($v_{\rm hel}=162.2$\,\kms, $\boldsymbol{\mu}=(-0.29,-1.12)$\,\masyr).
We refit $v_0$ and the systemic proper motion with these offsets held fixed. The field density uses observed velocities.

Giants contribute all four factors; BHB stars contribute velocity and proper motion; RR Lyrae stars contribute proper
motion only, because their velocities depend on pulsation phase and enter the RR Lyrae distance model instead
(Appendix~\ref{app:distance}). The proper-motion components are treated as independent, with the reported \gaia\
uncertainties and no intrinsic dispersion. The field density $B$ is a Gaussian kernel density estimate of the same
observables for stars at 60$'$--180$'$ that pass the same cuts, built separately for each combination of observables
a stellar type uses. The kernel covariance is the sample covariance of the field stars scaled by $N^{-2/(d+4)}$ (Scott's rule), for
$N$ stars in $d$ dimensions \citep{scipy2020}. Because $B$ is built from measured values, it already includes
measurement scatter and is not convolved again with individual errors.

The prior membership probability $f_i$ depends only on projected radius,
\begin{equation}
 f_i=\frac{A\,P(R_i)}{1+A\,P(R_i)},\qquad
 P(R)=\left(1+\frac{R^2}{\rh^2}\right)^{-2},
\end{equation}
where $R_i$ is the circular distance from the photometric center, $P$ is a circular Plummer profile whose center and
circularized half-light radius are fixed at their photometric values, and $A$, the ratio of the member to field density
at the center, is fitted. The factor $f_i$ is the spatial membership prior; it makes the model conditional on the observed positions.
The free parameters are $\boldsymbol{\theta}=(v_0,\sigv,\mu_{\alpha*,0},\mu_{\delta,0},\feh_0,\sigfeh,\ln A)$, with
uniform priors on the systemic velocity ($-400$ to $400$\,\kms), velocity dispersion (0--30\,\kms), each proper-motion
component ($-6$ to $6$\,\masyr), mean metallicity ($-4$ to 0 dex), metallicity dispersion (0--1.5 dex), and $\ln A$
($-15$ to 15). We sample with \texttt{emcee} \citep{emcee}. At the maximum-likelihood parameters, each star's
membership probability is
\begin{equation}
 p_{{\rm mem},i}=\frac{f_i\,C(\boldsymbol{y}_i\mid\boldsymbol{\theta})}{f_i\,C(\boldsymbol{y}_i\mid\boldsymbol{\theta})+(1-f_i)\,B(\boldsymbol{y}_i)}.
\end{equation}

The upper end of the \sigfeh\ posterior depends on the prior bound: the 95\% interval is
\SigFehPriorOldLo--\SigFehPriorOldHi\ dex with the 0--1.5 dex prior above and \SigFehPostLo--\SigFehPostHi\ dex with a
0--3 dex prior, which we report.

The kinematics-only model (\S\ref{sec:assoc}) uses a constant $f_i$ and sets $\Delta v_i=0$ so that the likelihood is independent of position. Metallicity is
omitted, and proper motions use the full \gaia\ covariance matrix with a \PmFloor\,\masyr\ floor added to the
uncertainties. Giants and BHB stars contribute velocities and proper motions, and RR Lyrae stars proper motions only.

We test \RobNvar\ variants of the field and proper-motion models. The alternative field regions are annuli at
60$'$--120$'$, 120$'$--180$'$, and 180$'$--360$'$, and the east, west, north, and south halves of the 60$'$--180$'$
annulus. We also halve or double the kernel bandwidth, and use the full \gaia\ proper-motion covariance with and
without a \PmFloor\,\masyr\ floor. The variants retain \RobNlo--\RobNhi\ stars with $p_{\rm mem}>0.9$ and \RobNhalfLo--\RobNhalfHi\ with
$p_{\rm mem}>0.5$ (adopted fit: \NMem\ and \NMemHalf). The maximum-likelihood systemic velocity changes by at most
\RobVshift\,\kms. Because the \gaia\ DR4 proper-motion uncertainties may be underestimated
\citep{gaiadr4,fabricius2026}, we also refit with all proper-motion errors scaled by 1.1 and 1.3: the systemic proper
motion moves by at most \PmErrShift\,\masyr, its uncertainty grows by \PmErrGrowTen\% and \PmErrGrowThirty\%, no member
is lost, and RR Lyrae star \RrlOutNo\ rises above $p_{\rm mem}=0.5$. Subtracting the DR4 tentative parallax-bias model
\citep{fabricius2026} leaves all stars of Table~\ref{tab:members} within the parallax cuts. The high-probability memberships are therefore stable to these choices; only low-probability memberships change.

\subsection{Association controls}\label{app:assoccal}\label{app:ctrl}

Varying the tolerances of the kinematic window of \S\ref{sec:assoc} from \BoxDvLo\ to \BoxDvHi\,\kms\ and from
\BoxDpmLo\ to \BoxDpmHi\,mas\,yr$^{-1}$ leaves at most \BoxMaxOut\ selected stars outside the $2a_h$ ellipse. Scaling
by area the number of stars at $60'$--$180'$ that fall in the kinematic window predicts \BoxFieldExp\ field stars in
that window within 60$'$, compared with \BoxNSel\ observed.

Initialized at the velocity and proper motion of the spatial-prior group, the kinematics-only mixture converges to a
narrow component at $v=$ \KinNarrowV\,\kms, with $\sigv=$ \KinNarrowSig\,\kms\ and proper motion
(\KinNarrowPmRa, \KinNarrowPmDec)\,\masyr. The highest-likelihood solution we find instead uses the member component
to describe local Sagittarius stars, with $v=$ \KinBroadV\,\kms, $\sigv=$ \KinBroadSig\,\kms, and the proper motion
of the local stream. We evaluate $p_{\rm kin}$ at the narrow \obj\ solution, which is a local likelihood maximum. The control tests below
start every fit from the local kinematic excess in the same way, so they calibrate this choice.

To predict how many selected stars would lie inside the $2a_h$ ellipse given DESI's uneven sampling,
we match each selected star ($p_{\rm kin}>0.5$) to stars
within 60$'$ with $p_{\rm kin}\leq0.5$ and the same DESI
targeting class. We weight these comparison stars with
Gaussian kernels in \gaia\ $G$ and $G_{\rm BP}-G_{\rm RP}$,
with standard deviations of 0.5 and 0.15 mag, respectively. Because the matched samples are small, we regularize the weighted fraction $p_i$ of these stars inside the ellipse
for selected star $i$ as $q_i=(n_{{\rm eff},i}\,p_i+1/2)/(n_{{\rm eff},i}+1)$, where $n_{{\rm eff},i}=1/\sum_j w_{ij}^2$
for the normalized weights $w_{ij}$. The predicted number inside the ellipse is $\sum_i q_i=$ \MaExp\ of the \SpN\
selected stars; \SpNin\ are observed there. This comparison takes the selected group as given; the controls below
test how often the selection itself produces such a group. Excluding BHB velocities from the kinematic fit leaves the
result unchanged: \BvNinW\ of the \BvNW\ selected stars lie inside the ellipse.

To test whether the group-finding procedure produces such concentrations elsewhere, we repeat it (i) at \AnANcen\ stream
positions with DESI sampling comparable to that of \obj, each scored at \AnOrient\ ellipse orientations; (ii) at
\AnBNcen\ positions shifted along the stream near \obj; and (iii) in \AnCOneN\ samples with kinematics shuffled among
stars of the same type within 40$'$ strips along the stream, with the candidate members retained or removed before
shuffling.

We select the \AnANcen\ control positions from a grid with $0.7^\circ$ spacing at distances of
$1.5^\circ$--$10.5^\circ$ from \obj. We require the numbers of preselected DESI stars within 20$'$ and
in the 60$'$--180$'$ annulus each to be within a factor of two of the corresponding count at \obj.
In the annulus, the median velocity and median proper-motion vector must also be within 40\,\kms\ and
0.5\,\masyr, respectively, of those around \obj.

At each position, we start the mixture fit within 60$'$ from the most significant local kinematic excess. We center a
window of 15\,\kms\ and 0.6\,\masyr\ on the velocity and proper motion of each star within 20$'$ of the trial center,
and choose the window with the smallest Poisson upper-tail probability for the count within 20$'$.
The expected count is the area-scaled count in the same window at 60$'$--180$'$, with zero counts replaced
by 0.5 before scaling.
Applied to \obj, this rule recovers the group of \S\ref{sec:assoc}.

To compare groups found at different positions, which differ in size and in how densely DESI sampled the area, we
need a single measure of spatial concentration. We ask how unlikely the observed concentration would be if the selected
stars were distributed like the other DESI stars at that position: if $k$ of the $n$ stars with $p_{\rm kin}>0.5$ lie
inside the ellipse, we score the group by $J=-\log_{10}\Pr[\mathrm{Binomial}(n,\bar q)\geq k]$, where
$\bar q=(N_{\rm in}+1/2)/(N_{\rm non}+1)$ is the regularized (unmatched) fraction of the $N_{\rm non}$ nonmembers within 60$'$ that lie
inside the ellipse ($N_{\rm in}$ of them). A larger $J$ means a group more concentrated on the ellipse than the local
sampling explains.

No control position or shuffled sample reaches the $J$ of \obj\ (\AnSv); the highest is \AnNullMax. The spatial
controls overlap, so they are not independent trials, and shuffling removes real kinematic substructure, so the
shuffled samples are not a complete null. We therefore use the controls to rank \obj\ against comparable positions,
not to assign a probability.

The photometric controls of \S\ref{sec:structure} use the same \TnCtlN\ positions. At each, we count
stars of the structural-fit sample inside an ellipse with the shape and $2a_h$ size of \obj\ and subtract the
area-scaled count in a 20$'$--50$'$ annulus. The excess is \TnVExcess\ stars at \obj\ and at most \TnCtlMaxExcess\ at
the controls; within $a_h$, the aperture of Figure~\ref{fig:discovery}d, it is \TnVExcessOneAh\ and at most
\TnCtlMaxExcessOneAh.

\section{Velocity errors and dispersion}\label{app:sigv}
\subsection{Dispersion posterior and sensitivity to the error model}\label{app:sigvsys}
As a local check of the velocity uncertainties adopted in \S\ref{sec:data}, we fit the distribution of velocity
differences for \CalPairs\ repeat-exposure pairs within 12$^\circ$ of \obj. The fitted Gaussian core has a
multiplicative error scale of \CalK\ and a per-exposure floor of \CalFloor\,\kms, below either adopted floor;
a broad component accounts for \CalTail\% of the pairs.

We fit the velocity dispersion \sigv\ with the velocity uncertainties of \S\ref{sec:data} held fixed and a uniform prior
$0<\sigv<30$\,\kms, and sample the posterior with \texttt{emcee} \citep{emcee}, as we do for the \LooNdrop\ refits with
one velocity member omitted (below). We obtain
$\sigv=$ \SigVPostPm\,\kms\ (\S\ref{sec:sigv} and Table~\ref{tab:props}).
As a check on sampling stability, the medians of \sigv\ from
the two halves of each chain agree to within
\LooHalfDmax\,\kms.

We test the sensitivity of the dispersion measurement to the adopted velocity errors and the inclusion of BHB velocities.
For each model we use \SnN\ conditional simulations at $\sigv=0$ (Appendix~\ref{app:sigvchk}) to estimate the
probability $p$ of a likelihood-ratio statistic $2\Delta\ln\mathcal{L}$ at least as large as observed.

Velocity offsets common to all exposures of a star, such as those from template mismatch, cancel in repeat-exposure differences.
Adding $s=1$, 1.5, or 2\,\kms\ in quadrature to each star's combined uncertainty raises $p$ from \SigVNullP\ to
\SigVStarOnePZero, \SigVStarOneFivePZero, or \SigVStarTwoPZero, respectively.
The data cannot distinguish $s$ from \sigv\ because they enter the member likelihood in the same way.
Using only the \NGiantVelW\ giants' velocities with the adopted errors gives a maximum-likelihood dispersion of
\SigVGiantsHat\,\kms\ ($p=$ \SigVGiantsPZero).

Refitting the full model with each velocity member omitted
in turn gives posterior medians of
\LooMedLo--\LooMedHi\,\kms\ (Appendix~\ref{app:sigvchk} gives the corresponding null tests).

Assuming dynamical equilibrium, we estimate the mass within the deprojected half-light radius as
$M_{1/2}=4\rh\sigv^2/G$, where \rh\ is the projected,
circularized half-light radius, and
$(M/L_V)_{1/2}=M_{1/2}/(L_V/2)$ \citep{wolf2010}.
We sample the adopted velocity-dispersion posterior and
propagate the angular-size, luminosity, and distance
uncertainties. Radius and luminosity share each distance draw, retaining the covariance induced by their
common distance.

\subsection{Frequentist checks}\label{app:sigvfc}\label{app:sigvchk}
Because the posterior near $\sigv=0$ depends on the prior, we also
characterize the dispersion with frequentist methods applied to the
same mixture likelihood: a Feldman--Cousins interval and a
simulation-calibrated test of $\sigv=0$.
The maximum-likelihood dispersion is \SigVHat\,\kms.
An approximate 95\% interval, \SigVFcLo--\SigVFcHi\,\kms, uses Feldman--Cousins likelihood-ratio ordering \citep{feldman1998}, with simulations generated at the fitted nuisance-parameter values for each trial dispersion.
To construct the interval, we simulate data sets at each
trial dispersion. We fit the mixture with \sigv\ held at the trial value and the other parameters free, draw each
star's membership from the resulting probabilities, and replace the velocities of the drawn members with values from a
Gaussian centered on $v_0+\Delta v_i$, with variance $\sigma_v^2+\epsilon_{v,i}^2$ for the trial $\sigma_v$. Other stars keep their observed
velocities. Positions, proper motions, metallicities, measurement
uncertainties, and the field comparison sample remain fixed.
We then refit the mixture to each simulated
data set, reevaluating both the member and background densities
at the simulated velocities.

At zero intrinsic dispersion, a likelihood-ratio statistic
$2\Delta\ln\mathcal{L}\geq\SigVNullObs$ occurs in a
fraction \SigVNullP\ of \SnN\ simulations, corresponding
to a one-sided Gaussian significance of
\SigVNullSig$\sigma$.
For comparison, the asymptotic approximation assigns equal weight to a point mass at zero and a $\chi^2$
distribution with one degree of freedom \citep{selfliang1987}, giving $p=$ \SnAsym\ for the adopted model.
We use the simulated probabilities because \SigVNullAtZeroPct\% of the null fits for this model return a
maximum-likelihood dispersion of zero, well above the asymptotic expectation of 50\%.

We repeat the null test with \SnLooN\ simulations per omission, leaving out each velocity member in turn.
Omitting the most metal-poor giant gives a maximum-likelihood dispersion of 1.4\,\kms\ ($p=$ \SnLooHi).
The other omissions give probabilities from \SnLooLo\ to \SnLooOtherMax.

The four accepted exposures of the most metal-poor giant span 1,035 days across three nights and are consistent
with a constant velocity ($\chi^2=1.67$ for three degrees of freedom, $p=0.64$). This sparse sampling does not
exclude binary motion.

\section{Metallicity measurements and calibration}\label{app:feh}
\subsection{\texttt{rvspecfit} metallicities}\label{app:fehrvs}
Metallicity errors are calibrated using
\CalFehPairs\ repeat pairs within 3$^\circ$ of \obj. For pipeline error
$\epsilon$, we adopt
$\sqrt{(\FehErrK\,\epsilon)^2+\FehErrFloor^2}$ dex per exposure
and combine measurements by inverse variance.
These errors underestimate the repeat scatter of metal-poor
giants by about \SfmPctG\%; we do not inflate the adopted errors, but increasing the member giants' errors
accordingly leaves the maximum-likelihood metallicity dispersion
unchanged at \SfmSigG\ dex. The more important limitation is the sensitivity of that dispersion to particular stars.

\citet{koposov2026} provide an empirical correction to the DR1 \texttt{rvspecfit} metallicities, derived by comparison
with APOGEE and GALAH for stars with $\log g>1.8$. We use the uncorrected values, for two reasons. First,
\NGiantLowLogg\ of the \NGiantVelW\ member giants have $\log g<1.8$, so applying the correction would
require either extrapolating it or placing only some of the giants on the corrected scale. Second, the corrected values
still differ by about 0.2 dex from reference measurements of very metal-poor stars \citep{koposov2026}, so the
correction would not remove the calibration uncertainty that matters most here. Our metallicities are therefore on the
uncorrected \texttt{rvspecfit} scale; Appendix~\ref{app:cat} compares them with an alternative
calcium-triplet metallicity scale derived from the same spectra.

For the metallicity-spread sensitivity tests (\S\ref{sec:feh}), we hold the selected giant membership fixed
and fit a Gaussian metallicity distribution with each star's measurement variance added to the intrinsic variance. We
profile over the mean metallicity and obtain approximate one-sided 95\% lower bounds from
$2\Delta\ln\mathcal{L}=2.706$. We repeat this calculation after omitting each giant and each pair of giants, and
after adding the same extra uncertainty independently in quadrature to each star's error.
These profile-likelihood bounds are not the 95\% posterior interval quoted in \S\ref{sec:feh}.

Using the repeat-exposure calibration for metal-poor giants and omitting the most metal-poor member gives a
dispersion of 0.26 dex with a one-sided 95\% lower bound of 0.14 dex. Adding independent per-star offsets in
quadrature reduces this bound to 0.10 dex for offsets of 0.10 dex and to zero for offsets of 0.15 dex.
Such offsets would be undetectable in repeat-exposure differences if constant for each star.

\subsection{Calcium-triplet estimator}\label{app:cat}
\begin{figure}[t]
\centering
\includegraphics[width=0.5\textwidth]{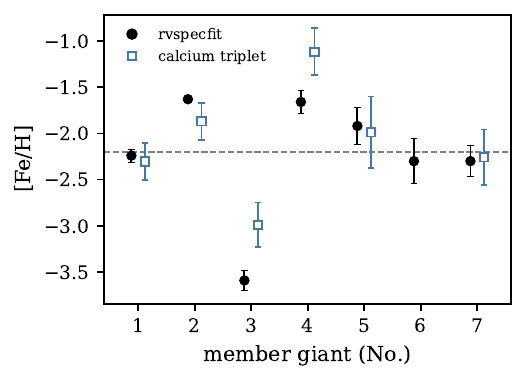}
\caption{The calcium triplet places the most metal-poor giant closer to the others than \texttt{rvspecfit} does.
Metallicities of the \NGiantVelW\ member giants from
\texttt{rvspecfit} (filled circles; the values used to fit the metallicity spread) and the calcium triplet (open squares; the
\citet{navabi2026} relation on the globular-cluster scale).
Stars are numbered as in Table~\ref{tab:members}. Triplet errors include the equivalent-width
noise and the scatter of the relation, but not the coefficient and
distance terms shared by all stars. Star No.~\CatOmitNo\ has no usable triplet measurement.
The dashed line marks the mean \texttt{rvspecfit} \feh\ of the giants (\S\ref{sec:feh}).}
\label{fig:fehstars}
\end{figure}

The calcium-triplet analysis provides an alternative metallicity
estimator based on equivalent widths measured from the same DESI spectra.
We fit each line in the rest-frame DESI coadds with a Gaussian profile (standard deviation $\sigma_\lambda\geq0.6$\,\AA)
on a linear continuum, using the bandpasses of \citet{cenarro2001} converted from air to vacuum wavelengths. We integrate
the fitted profile over each line bandpass, and 100 noise realizations give the measurement errors.
When a star has multiple coadded spectra, we measure the
summed equivalent width separately in each and combine
these measurements by inverse variance.
We require a fractional uncertainty in the summed equivalent width below \CatErrLim\% and S/N $\geq$ \CatSnLim\ per pixel
in the triplet region. The first cut removes one giant (No.~\CatOmitNo\ in Table~\ref{tab:members}; \CatOmitErr\%).
Table~\ref{tab:members} lists the triplet metallicities,
and Figure~\ref{fig:fehstars} compares them with
\texttt{rvspecfit}; equivalent widths are provided in the
machine-readable table.

We convert the summed equivalent width to metallicity using
the functional form of the \gaia\ $G$ calibration of
\citet{navabi2026}, with
$M_G=G-2.74\,E(B-V)-(m-M)$.
Because that relation was calibrated with Gaussian--Lorentzian line profiles, we check the scale of our Gaussian
measurements against DESI globular-cluster spectra processed identically. We select cluster members using a mixture with \gaia\ DR3 proper motions but no metallicity term.
A refit with DR4 proper motions allowing an intrinsic proper-motion dispersion retains
\FarCalKept\ of the \FarCalN\ calcium-triplet calibration giants in Table~\ref{tab:gccontrols}.
We adopt cluster distances and metallicities from the Local Volume Database \citep{pace2025} and references therein,
reddenings from \citet{harris1996}, and only clusters with $E(B-V)<0.3$, to limit sensitivity to extinction
corrections.

The \CatNgcCal\ calibration clusters span
\CatCalFehLo\ to \CatCalFehHi\ in \feh.
The fitted slope comparing cluster calcium-triplet metallicities
with their literature values is \NavStretch\ (95\% interval:
\NavStretchLo--\NavStretchHi), consistent with unity.
We apply a shared zero-point shift of \NavZp\ dex to place the
\obj\ estimates on this cluster scale.
The most metal-poor giant (No.~\StarBNo\ in Table~\ref{tab:members}) lies below the tested
metallicity range. Although the original relation extends to
$\feh\approx-4$, our DESI cluster calibration does not test it there.

\subsection{Triplet uncertainties and the most metal-poor giant}

The per-star triplet metallicity errors (Figure~\ref{fig:fehstars}
and the machine-readable table) combine the equivalent-width
noise with a \NavScat\ dex calibration-scatter term, based on
the residuals reported by \citet{navabi2026}. Distance and calibration-coefficient uncertainties are
shared between stars and are excluded from the tabulated
errors. When propagating coefficient uncertainties, we
treat the different coefficients as independent because
the calibration does not publish their covariance. For the triplet dispersion tests of \S\ref{sec:feh}, we add the
coefficient and distance terms to the tabulated errors in quadrature and treat the resulting errors as independent
between stars, although those terms are shared.

The calcium triplet places the most metal-poor giant closer to the others than \texttt{rvspecfit} does. The triplet
metallicities of the two giants with the highest-S/N spectra differ by \CatPairDHead\ dex (95\% interval: \CeLo--\CeHi\
dex, including measurement and calibration uncertainties), compared with \CatPairRvs\ dex from \texttt{rvspecfit}. These
giants (Nos.~\StarANo\ and \StarBNo\ in Table~\ref{tab:members}) are also the most metal-rich and most metal-poor in
the \texttt{rvspecfit} measurements.
Gaussian--Lorentzian line profiles give \ProfPairGL\ dex. This comparison uses the same spectra as
\texttt{rvspecfit}, so it compares estimators rather than independent observations.

The \texttt{rvspecfit} metallicity of the most metal-poor giant
is stable across exposures and fitting choices. Across its \NoFourNacc\ accepted exposures
it ranges from \NoFourFehLo\ to \NoFourFehHi; omitting the exposure that drives its low spectroscopic gravity gives
$\log g=$ \NoExpLogg\ and $\feh=$ \NoExpFeh; and the pipeline fit to its coadded spectrum differs from our
exposure-combined value by \CoaddDfehB\ dex.

The calcium-triplet dispersion of the six giants, \FehCatSpread\ dex, is less robust to omitting single stars than the \texttt{rvspecfit} dispersion.
Omitting the giant with the highest triplet metallicity (No.~\CatExtRichNo\ in Table~\ref{tab:members}) gives a
maximum-likelihood dispersion of \FehCatDropRichMl\ dex, with a one-sided 95\% lower bound of zero; omitting the most
metal-poor giant gives \FehCatDropPoorMl\ dex, with a lower bound of \FehCatDropPoorLo\ dex.

\subsection{Globular-cluster controls}\label{app:gcctl}
Most globular clusters show little internal spread in iron, so DESI measurements of cluster giants show how large an
apparent spread the measurement errors and the pipeline alone can produce. We select giants with membership probability above 0.9 in the mixture without metallicity (Appendix~\ref{app:cat}),
$\log g<3.6$, and temperatures in the range of the \obj\ giants.
For each of the \RvsNcl\ clusters with at least 15 such giants, we draw 1,000 samples of \NGiantVelW\ giants.
Within each draw, we match the \obj\ giants in order of increasing S/N (Table~\ref{tab:members}).
For each, we randomly choose among the three unused cluster giants closest in $\log(\mathrm{S/N})$.
We fit all \RvsDrawN\ samples with the same maximum-likelihood procedure used for \obj.

The cluster samples give a median dispersion of \RvsDrawMed\ dex and a maximum of \RvsDrawMax\ dex, compared with
\SigFehHat\ dex for \obj. Replacing the spectroscopic gravities of the most metal-rich and most metal-poor giants with
photometric estimates gives a maximum-likelihood dispersion of \SfxMl\ dex, still above every cluster sample. The samples reuse stars and clusters, so
they are not independent trials.

Table~\ref{tab:gccontrols} summarizes the 25 clusters used in one or both metallicity tests.
Eight of the \RvsNcl\ \texttt{rvspecfit} control clusters have literature metallicities listed there,
spanning $\feh=-2.02$ to $-1.41$. Whiting~1 has no listed metallicity.

\begin{deluxetable*}{lrrrrrrr}
\tabletypesize{\scriptsize}
\tablewidth{0pt}
\tablecaption{Globular-cluster controls for the metallicity tests\label{tab:gccontrols}}
\tablehead{\colhead{Cluster} & \colhead{\feh} & \colhead{$N_{\rm RVS}$} & \colhead{$N_{\rm CaT}$} &
\colhead{$T_{\rm eff}$ (K)} & \colhead{$\log g$} & \colhead{$M_V$ (mag)} & \colhead{S/N}}
\startdata
Eridanus & $-1.29$ & \nodata & 7 & $3571.0$--$5312.0$ & $-0.21$--$3.18$ & $-2.5$--$-0.2$ & $13.6$--$74.4$ \\
NGC 1904 & $-1.59$ & \nodata & 20 & $4646.0$--$5708.0$ & $0.70$--$3.25$ & $-2.6$--$3.5$ & $13.9$--$127.7$ \\
NGC 2419 & $-2.02$ & 50 & 48 & $4580.0$--$5534.0$ & $1.06$--$3.51$ & $-2.8$--$0.6$ & $10.2$--$87.4$ \\
NGC 4147 & $-1.80$ & 18 & 32 & $4993.0$--$6951.0$ & $0.94$--$3.58$ & $0.0$--$2.8$ & $10.0$--$100.6$ \\
NGC 5024 & $-1.95$ & 41 & 96 & $5030.0$--$6981.0$ & $1.78$--$3.59$ & $-1.0$--$4.3$ & $10.3$--$111.5$ \\
\enddata
\tablecomments{The first five clusters are shown. The complete table of 25 clusters is available in machine-readable form.
\feh\ is the literature mean from the Local Volume Database \citep{pace2025}.
$N_{\rm RVS}$ and $N_{\rm CaT}$ count giants used for the \texttt{rvspecfit} and calcium-triplet tests, respectively.
An ellipsis indicates an unused sample ($-1$ in the machine-readable counts).
The ranges give minima and maxima for the triplet sample. S/N refers to the triplet region.}
\end{deluxetable*}

\section{Orbital comparison and tidal constraints}\label{app:dynamics}
\subsection{Orbital comparison}\label{app:integrals}\label{app:align}
To compare the orbit of \obj\ with that of Sagittarius, we transform the observed phase-space coordinates using the
Astropy Galactocentric frame, adopting a Solar distance of
8.122 kpc, height of 20.8 pc, and velocity
$(v_X,v_Y,v_Z)=(12.9,245.6,7.78)$\,\kms.
For each object we compute the present-day orbital angular
momentum, $\mathbf{L}=\mathbf{r}\times\mathbf{v}$, from its
Galactocentric position and velocity in this right-handed frame,
in which the disk rotates with $L_z<0$. The Sagittarius
particles are transformed from their model sky positions,
distances, proper motions, and line-of-sight velocities in the
same way, so that all angular momenta share one frame. The
orbital pole is the direction $\hat{\mathbf{L}}=\mathbf{L}/|\mathbf{L}|$,
plotted in Figure~\ref{fig:polemain}a at longitude
$\arctan(\hat L_y/\hat L_x)$ (in the quadrant of
$(\hat L_x,\hat L_y)$) and latitude $\arcsin\hat L_z$. The
angle between two orbits is
$\theta=\arccos(\hat{\mathbf{L}}_1\cdot\hat{\mathbf{L}}_2)$, so
$\theta=180^\circ$ is exact counter-rotation.

For the 1,000 orbit realizations, we hold the sky position
fixed and draw the distance, systemic velocity, and two
proper-motion components independently from Gaussian
distributions with their adopted uncertainties. We add
\PmFloor\,\masyr\ in quadrature to each proper-motion uncertainty.
We integrate approximately 3 Gyr backward and 0.25 Gyr
forward in the time-dependent Milky Way--LMC potential.
The reported pericenter and apocenter are the minimum and
maximum Galactocentric radii over this interval.

\begin{figure*}
\centering
\includegraphics[width=\textwidth]{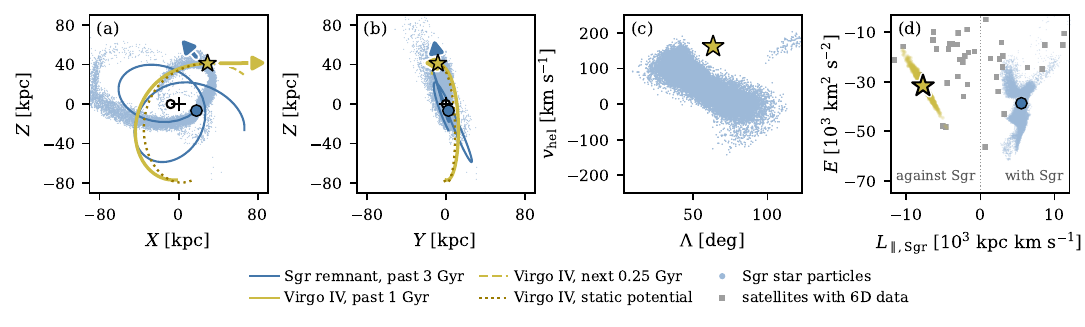}
\caption{\obj\ counter-rotates relative to the Sagittarius stream. (a, b) Galactocentric projections of the \citet{vasiliev2021}
$N$-body model (doi:10.5281/zenodo.4300977): present-day star particles (light blue) and the remnant's trajectory over the
past 3 Gyr (blue). Yellow: the orbit of \obj\ from its median phase-space position in the same time-dependent
potential, 1 Gyr back (solid; the integration extends to 3 Gyr) and 0.25 Gyr forward (dashed); dotted dark yellow: the past 1 Gyr in the static
\texttt{MilkyWayPotential2022} of \texttt{gala} \citep{pricewhelan2017}. Star: \obj\ today; blue circle: the Sagittarius remnant today. Arrows: present velocity of \obj\ (yellow) and mean velocity of the
stream particles within 3$^\circ$ and at 40--75 kpc (blue), drawn to a common scale; the velocity of \obj\ lies mostly along $X$, so its arrow in (b) is short. Open circle: the Sun; plus: the Galactic center (they coincide in b).
(c) Heliocentric velocity against the Sagittarius-aligned stream longitude $\Lambda$ of \citet{vasiliev2021} for
particles at 40--75 kpc and stream latitude $|B| < 10^\circ$; star: the systemic velocity of \obj. (d) Energy in the present-day Milky Way potential of the \citet{vasiliev2021} model against $L_{\parallel,\rm Sgr}$, the
component of angular momentum along the orbital pole of the Sagittarius remnant, for \obj\ (star; yellow points: orbit
realizations), the Sagittarius remnant
(blue circle), and all present-day Sagittarius particles (light blue). Every particle has $L_{\parallel,\rm Sgr}>0$ and every realization of \obj\ has $L_{\parallel,\rm Sgr}<0$.
Gray squares show Milky Way and LMC satellites other than
Sagittarius with full phase-space data in the Local Volume Database.
Orbital-pole angles are compared in Figure~\ref{fig:polemain}.}
\label{fig:orbit}\label{fig:integrals}
\end{figure*}

Figure~\ref{fig:orbit} compares the inferred orbit with the
Sagittarius model, whose remnant is the surviving Sagittarius
dwarf and whose particles near \obj\ are stripped debris.
Over the orbit realizations, the paths of \obj\ and the remnant
come within a median of \OvPathMin\ kpc of each other, but at
different times; their median minimum separation at the same
time is \OvSyncMin\ kpc
(16th--84th percentiles: \OvSyncLo--\OvSyncHi\ kpc),
so the apparent crossing does not imply a close encounter.

The energies in Figure~\ref{fig:orbit}d use the present-day Milky Way potential
without the LMC. These energies describe the present phase-space
positions and are not conserved in the time-dependent
Milky Way--LMC integration.

The \citet{vasiliev2021} model follows debris stripped during the past 3 Gyr. Over that interval, the remnant's
orbital pole remains within \PwRemMax$^\circ$ of its present direction, and the present-day poles of all \PwNunb\
stripped particles lie within \PwPartMax$^\circ$ of that direction, whereas the pole of \obj\ lies \IoAng$^\circ$ from it. The observed
stream shows similarly small changes: $10.4\pm2.6^\circ$ between the leading and trailing arms \citep{johnston2005} and
less than about $10^\circ$ over approximately $100^\circ$ along the leading arm \citep{belokurov2014}. Distant material
proposed to originate from earlier stripping also has angular momentum similar to that of Sagittarius
\citep{bayer2026}.

To check for other known streams near \obj, we use the \texttt{galstreams} library (v1.2.1; \citealt{mateu2023}):
only Sagittarius and Pal~5 tracks appear within 5$^\circ$. The Pal~5 tracks lie at much smaller distances and have different radial velocities and proper
motions.

\subsection{Tidal-radius estimate}\label{app:tides}
The Jacobi radius $r_J$ estimates the scale beyond
which Galactic tides can remove stars. If the stellar mass
alone gives $r_J$ smaller than the half-light radius, a system
of the observed size would be vulnerable to stripping unless
it contains additional mass. We evaluate $r_J$ at pericenter,
where tides are strongest, and at the present Galactocentric
radius.

For bound mass $m$, we estimate the Jacobi radius as
\citep[e.g.,][]{renaud2011}
\begin{equation}
 r_J=\left[\frac{Gm}{\Omega^2-\partial^2\Phi/\partial R^2}\right]^{1/3},
\end{equation}
where $R$ is Galactocentric radius and $\Omega$ is the circular
frequency. We use the direction-averaged, present-day Milky Way
potential of \citet{vasiliev2021}, excluding the LMC, evaluated
at pericenters inferred from the time-dependent Milky Way--LMC
orbits. This is a local tidal estimate rather than an evolution
model for an eccentric orbit.

At the median pericenter, \TdPeri\ kpc, the inferred stellar mass gives $r_J=\TdRjStars\,\rh$. Across the
16th--84th percentile pericenter range, this varies from \TdRjStarsLo\ to \TdRjStarsHi\,\rh. Reaching $r_J=\rh$ requires approximately
\TdMrh\,$M_\odot$ of bound mass, including all mass within the Jacobi radius. At the present Galactocentric radius of \obj, \TdRnow\ kpc, the stellar mass alone gives $r_J=\TdRjStarsNow\,\rh$, and
$r_J\geq\rh$ requires a bound mass of at least \TdMrhNow\,$M_\odot$, well above the inferred stellar mass.

If unbound stars expand at a speed comparable to the observed line-of-sight dispersion of \SigVPostMed\,\kms, they would cross one projected half-light radius in about \TdExpMyr\ Myr.
Because the stellar mass alone places the Jacobi radius inside the half-light radius both now and at pericenter, escaping stars would be drawn out along the orbit rather than remain in the nearly round configuration observed (ellipticity \Ell).
\obj\ is now at \TdRnow\ kpc, between pericenter and apocenter, where debris is less likely to bunch up near an orbital turning point.
Even if the intrinsic dispersion is much smaller than measured, the characteristic tidal timescale at pericenter, $\Omega^{-1}$, is only about \TdTideMyr\ Myr.
Both timescales are short compared with the several Gyr that \obj\ has plausibly spent on this orbit.
The nearly round morphology therefore argues against a purely stellar system undergoing sustained disruption,
although its projected appearance depends on the viewing geometry and disruption history.

\subsection{Search for tidal debris}\label{app:debris}
We search DESI for giants with $\feh<-1.8$ and BHB stars that match the sky positions, distances, velocities, and proper
motions along at least one of 300 orbit realizations, masking known dwarfs. Control tracks, displaced from the predicted track on the sky or in velocity,
provide the comparison counts. At 1$^\circ$--3$^\circ$ from \obj, we find \DbNearOnW\ matched giants, compared with a
control mean of \DbNearCtl, and \DbBhbNearOnW\ matched BHB stars, compared with \DbBhbNearCtl. Along the predicted
trailing track we find \DbTrailOnS\ giants, compared with \DbTrailCtlS\,$\pm$\,\DbTrailSdS\ (mean and standard deviation) in the controls. Because DESI
sampling varies strongly across this region, including specific targeting of Sagittarius, we do not convert these counts
into a limit on debris luminosity.

\bibliographystyle{aasjournalv7.1}
\bibliography{ms}

\global\suppressAffiliationsfalse
\allauthors

\end{document}

%% file: numbers.tex
\newcommand{\AnANcen}{160}
\newcommand{\AnBNcen}{30}
\newcommand{\AnCOneN}{1,000}
\newcommand{\AnNullMax}{6.3}
\newcommand{\AnOrient}{12}
\newcommand{\AnSv}{9.6}
\newcommand{\AnaN}{11}
\newcommand{\AnaNres}{nine}
\newcommand{\AnaSigMax}{6.3}
\newcommand{\AnaSigMed}{3.8}
\newcommand{\AnaSigMin}{2.5}
\newcommand{\ApoV}{$76^{+18}_{-9}$}
\newcommand{\BackupExpNo}{7}
\newcommand{\BoxDpm}{0.6}
\newcommand{\BoxDpmHi}{0.8}
\newcommand{\BoxDpmLo}{0.4}
\newcommand{\BoxDv}{15}
\newcommand{\BoxDvHi}{20}
\newcommand{\BoxDvLo}{10}
\newcommand{\BoxExpIn}{1.3}
\newcommand{\BoxFieldExp}{0.2}
\newcommand{\BoxMaxOut}{3}
\newcommand{\BoxNSel}{12}
\newcommand{\BvNW}{12}
\newcommand{\BvNinW}{11}
\newcommand{\CaDoff}{4}
\newcommand{\CaDoffSig}{1.0}
\newcommand{\CalFehPairs}{59,312}
\newcommand{\CalFloor}{0.74}
\newcommand{\CalK}{1.01}
\newcommand{\CalPairs}{70,537}
\newcommand{\CalTail}{4}
\newcommand{\CatCalFehHi}{$-$1.20}
\newcommand{\CatCalFehLo}{$-$2.35}
\newcommand{\CatErrLim}{25}
\newcommand{\CatExtRichNo}{4}
\newcommand{\CatNgcCal}{24}
\newcommand{\CatOmitErr}{31}
\newcommand{\CatOmitNo}{6}
\newcommand{\CatOmitWhy}{summed equivalent-width error 31\%, triplet S/N 11.8 per pixel}
\newcommand{\CatPairDHead}{1.12}
\newcommand{\CatPairRvs}{1.97}
\newcommand{\CatSnLim}{10}
\newcommand{\CeHi}{1.64}
\newcommand{\CeLo}{0.69}
\newcommand{\CmpMargin}{1.0}
\newcommand{\CmpMarginIn}{1.1}
\newcommand{\CoaddDfehB}{0.06}
\newcommand{\CoaddDfehMed}{0.01}
\newcommand{\CoaddDvMed}{0.04}
\newcommand{\DFehSgr}{1.3}
\newcommand{\DbBhbNearCtl}{0.0}
\newcommand{\DbBhbNearOnW}{zero}
\newcommand{\DbNearCtl}{0.2}
\newcommand{\DbNearOnW}{zero}
\newcommand{\DbTrailCtlS}{4}
\newcommand{\DbTrailOnS}{2}
\newcommand{\DbTrailSdS}{2}
\newcommand{\DecCen}{$-$5.399}
\newcommand{\DepthG}{25.0}
\newcommand{\Dkpc}{$56.0 \pm 3.9$}
\newcommand{\Dm}{$18.74 \pm 0.15$}
\newcommand{\DmBhb}{18.79}
\newcommand{\DmBhbErr}{0.10}
\newcommand{\DmBhbSys}{0.09}
\newcommand{\DmGaroLZ}{0.08}
\newcommand{\DmLiMix}{18.95}
\newcommand{\DmLiMixErr}{0.26}
\newcommand{\DmPwzMixN}{229}
\newcommand{\DmStat}{0.05}
\newcommand{\DmSys}{0.15}
\newcommand{\DmTestHi}{18.78}
\newcommand{\DmTestLo}{18.74}
\newcommand{\DvSgr}{97}
\newcommand{\ElFracGe}{44}
\newcommand{\ElNinj}{200}
\newcommand{\ElVfour}{0.29}
\newcommand{\Ell}{$0.23 \pm 0.14$}
\newcommand{\FarCalKept}{1,184}
\newcommand{\FarCalN}{1,192}
\newcommand{\Feh}{$-2.2 \pm 0.3$}
\newcommand{\FehCatDropPoorLo}{0.07}
\newcommand{\FehCatDropPoorMl}{0.34}
\newcommand{\FehCatDropRichMl}{0.31}
\newcommand{\FehCatSpread}{0.51}
\newcommand{\FehCatSpreadLo}{0.28}
\newcommand{\FehErrFloor}{0.03}
\newcommand{\FehErrK}{1.80}

\newcommand{\FehPairOmitLo}{0.10}
\newcommand{\FehRrl}{$-$2.22}
\newcommand{\FigOneOverlapG}{19.2}
\newcommand{\FigOneOverlapNos}{5--7}
\newcommand{\FitRegionOverAhW}{six}
\newcommand{\GcBigName}{Whiting~1}
\newcommand{\GcBigRatio}{18}
\newcommand{\HaloRrlMax}{0.1}
\newcommand{\IoAng}{160}
\newcommand{\IoAngStream}{164}
\newcommand{\IoAntiOff}{20}
\newcommand{\IsoOffV}{0.07}
\newcommand{\KinBroadSig}{21}
\newcommand{\KinBroadV}{65}
\newcommand{\KinNarrowPmDec}{$-$1.12}
\newcommand{\KinNarrowPmRa}{$-$0.29}
\newcommand{\KinNarrowSig}{2.6}
\newcommand{\KinNarrowV}{161.9}
\newcommand{\KirbyPred}{$-$2.4}
\newcommand{\LiFehMem}{$-2.56$}
\newcommand{\LiFehMemErr}{0.32}
\newcommand{\LooHalfDmax}{0.08}
\newcommand{\LooMedHi}{4.3}
\newcommand{\LooMedLo}{2.6}
\newcommand{\LooNdrop}{nine}
\newcommand{\LvdbRelease}{v1.1.1}
\newcommand{\MLhalfMed}{$1{,}100^{+2{,}100}_{-800}$}
\newcommand{\MLhalfOrder}{$10^{3}$}
\newcommand{\MV}{$-3.8 \pm 0.5$}
\newcommand{\MVCalDHi}{370}
\newcommand{\MVCalDLo}{23}
\newcommand{\MVCalExpHi}{0.47}
\newcommand{\MVCalExpLo}{0.28}
\newcommand{\MVCalExpMed}{0.37}
\newcommand{\MVCalMvBright}{$-$9.4}
\newcommand{\MVCalMvFaint}{$-$1.2}
\newcommand{\MVCalN}{27}
\newcommand{\MVCalOff}{$-$0.05}
\newcommand{\MVCalOffErr}{0.11}
\newcommand{\MVCalScat}{0.46}
\newcommand{\MVCount}{$-4.3 \pm 0.3$}
\newcommand{\MVCountDelta}{0.5}
\newcommand{\MVLitPairN}{16}
\newcommand{\MVLitPairNsys}{13}
\newcommand{\MVLitPairScat}{0.51}
\newcommand{\MaExp}{1.6}
\newcommand{\MhalfMed}{$1.6^{+2.7}_{-1.1}$}
\newcommand{\Mstar}{$2.9^{+1.6}_{-1.1}\times10^3$}
\newcommand{\MstarToLV}{1.0}
\newcommand{\MuV}{$30.6 \pm 0.5$}
\newcommand{\NClsCandSize}{8}
\newcommand{\NClsDwarfSize}{60}
\newcommand{\NClsGcSize}{184}
\newcommand{\NClsUfcsSize}{30}
\newcommand{\NDwarfAll}{60}
\newcommand{\NDwarfMoreDiffuse}{three}
\newcommand{\NDwarfPre}{11}
\newcommand{\NFitRegion}{432}
\newcommand{\NGiantLowLogg}{three}
\newcommand{\NGiantVelW}{seven}
\newcommand{\NMem}{10}
\newcommand{\NMemBhb}{two}
\newcommand{\NMemGiant}{seven}
\newcommand{\NMemHalf}{11}
\newcommand{\NMemRrl}{two}
\newcommand{\NPhotSixty}{32,017}
\newcommand{\NVelMemW}{nine}
\newcommand{\NavScat}{0.20}
\newcommand{\NavStretch}{1.00}
\newcommand{\NavStretchHi}{1.13}
\newcommand{\NavStretchLo}{0.90}
\newcommand{\NavZp}{+0.17}
\newcommand{\NoExpFeh}{$-$3.57}
\newcommand{\NoExpLogg}{1.55}
\newcommand{\NoFourFehHi}{$-$3.52}
\newcommand{\NoFourFehLo}{$-$3.66}
\newcommand{\NoFourNacc}{four}
\newcommand{\NstarsFit}{10,766}
\newcommand{\Nsys}{$433^{+76}_{-66}$}
\newcommand{\OutNo}{12}
\newcommand{\OutRell}{49.1}
\newcommand{\OvPathMin}{3}
\newcommand{\OvSyncHi}{24}
\newcommand{\OvSyncLo}{13}
\newcommand{\OvSyncMin}{21}
\newcommand{\PBDeg}{47.2}
\newcommand{\PDrOneSgrN}{599}
\newcommand{\PDrOneSgrVMedian}{65}
\newcommand{\PLDeg}{347.7}
\newcommand{\PRrlExpected}{1.0}
\newcommand{\PRrlOnW}{six}
\newcommand{\PRrlRadiusArcmin}{20}
\newcommand{\PSearchSqrtTsR}{13}
\newcommand{\PeriV}{$31^{+6}_{-5}$}
\newcommand{\PlummerTwoAhPct}{80}
\newcommand{\PmDec}{$-1.12^{+0.01}_{-0.01}$}
\newcommand{\PmErrGrowTen}{10}
\newcommand{\PmErrGrowThirty}{29}
\newcommand{\PmErrShift}{0.002}
\newcommand{\PmFloor}{0.008}
\newcommand{\PmRa}{$-0.29^{+0.02}_{-0.02}$}
\newcommand{\PmSepSgr}{1.0}
\newcommand{\PmSepSgrKms}{260}
\newcommand{\PmemEdgeNo}{8}
\newcommand{\PmemEdgeVal}{0.896}
\newcommand{\ProfPairGL}{0.95}
\newcommand{\PwNunb}{88,329}
\newcommand{\PwPartMax}{55}
\newcommand{\PwRemMax}{18}
\newcommand{\QsoN}{37,629}
\newcommand{\QsoNdisk}{377}
\newcommand{\QsoSysDec}{4.4}
\newcommand{\QsoSysRa}{7.9}
\newcommand{\RaCen}{221.558}
\newcommand{\Rah}{$10.5^{+1.9}_{-1.5}$}
\newcommand{\RelDrOneN}{six}
\newcommand{\RelMemN}{12}
\newcommand{\Rh}{$9.1^{+1.4}_{-1.2}$}
\newcommand{\RhDeprojPc}{199}
\newcommand{\RhPc}{$149^{+25}_{-21}$}
\newcommand{\RobNhalfHi}{12}
\newcommand{\RobNhalfLo}{11}
\newcommand{\RobNhi}{11}
\newcommand{\RobNlo}{10}
\newcommand{\RobNvar}{11}
\newcommand{\RobVshift}{0.01}
\newcommand{\RrlClsLowNo}{R4}
\newcommand{\RrlDrFourDG}{0.05}
\newcommand{\RrlMixNfit}{17}
\newcommand{\RrlMixNhalfW}{three}
\newcommand{\RrlMixNmem}{3.7}
\newcommand{\RrlMixNmemHi}{6.0}
\newcommand{\RrlMixNmemLo}{2.2}
\newcommand{\RrlNoRfourShift}{0.01}
\newcommand{\RrlNoRfourStat}{0.11}
\newcommand{\RrlOutNo}{R1}
\newcommand{\RrlOutPmSig}{3.1}
\newcommand{\RrlSensMax}{0.002}
\newcommand{\RrlTabFourANo}{8}
\newcommand{\RrlTabFourAR}{R7}
\newcommand{\RrlTabFourBNo}{10}
\newcommand{\RrlTabFourBR}{R4}
\newcommand{\RrlVelN}{10}
\newcommand{\RvsDrawMax}{0.46}
\newcommand{\RvsDrawMed}{0.15}
\newcommand{\RvsDrawN}{9,000}
\newcommand{\RvsNcl}{nine}
\newcommand{\SdmFit}{0.06}
\newcommand{\SdmFitHi}{0.17}
\newcommand{\SdmFitLo}{0.03}
\newcommand{\SdmPriHi}{0.6}
\newcommand{\SdmPriLo}{0.02}
\newcommand{\SearchThresh}{5.4}
\newcommand{\SfmPctG}{25}
\newcommand{\SfmSigG}{0.62}
\newcommand{\SfxMl}{0.54}
\newcommand{\SgrBandPct}{90}
\newcommand{\SgrFehLowPct}{3}
\newcommand{\SgrSkyPct}{10}
\newcommand{\SigFehDropPoor}{0.27}
\newcommand{\SigFehDropPoorLo}{0.16}
\newcommand{\SigFehHat}{0.62}
\newcommand{\SigFehPostHi}{1.74}
\newcommand{\SigFehPostLo}{0.45}
\newcommand{\SigFehPostMed}{0.78}
\newcommand{\SigFehPriorOldHi}{1.37}
\newcommand{\SigFehPriorOldLo}{0.45}
\newcommand{\SigPulsAb}{20}
\newcommand{\SigPulsC}{7}
\newcommand{\SigVFcHi}{7.0}
\newcommand{\SigVFcLo}{0.9}
\newcommand{\SigVGiantsHat}{2.3}
\newcommand{\SigVGiantsPZero}{0.018}
\newcommand{\SigVHat}{2.5}
\newcommand{\SigVNullAtZeroPct}{77}
\newcommand{\SigVNullObs}{2.8}
\newcommand{\SigVNullP}{0.014}
\newcommand{\SigVNullPct}{1.4}
\newcommand{\SigVNullSig}{2.2}
\newcommand{\SigVPostMed}{3.4}
\newcommand{\SigVPostPm}{$3.4^{+2.1}_{-1.5}$}
\newcommand{\SigVStarOneFivePZero}{0.098}
\newcommand{\SigVStarOnePZero}{0.044}
\newcommand{\SigVStarTwoPZero}{0.190}
\newcommand{\SmtDahMax}{0.6}
\newcommand{\SnAsym}{0.048}
\newcommand{\SnLooHi}{0.12}
\newcommand{\SnLooLo}{0.006}
\newcommand{\SnLooN}{2,000}

\newcommand{\SnLooOtherMax}{0.051}
\newcommand{\SnN}{10,000}
\newcommand{\SpN}{12}
\newcommand{\SpNin}{11}
\newcommand{\StarANo}{2}
\newcommand{\StarBNo}{3}
\newcommand{\TdExpMyr}{40}
\newcommand{\TdMrh}{$7\times10^{4}$}
\newcommand{\TdMrhNow}{$2\times10^{4}$}
\newcommand{\TdMrhOverMstar}{24}
\newcommand{\TdPeri}{31}
\newcommand{\TdRjStars}{0.35}
\newcommand{\TdRjStarsHi}{0.40}
\newcommand{\TdRjStarsLo}{0.30}
\newcommand{\TdRjStarsNow}{0.50}
\newcommand{\TdRnow}{51}
\newcommand{\TdTideMyr}{160}
\newcommand{\TnCtlMaxExcess}{156}
\newcommand{\TnCtlMaxExcessOneAh}{47}
\newcommand{\TnCtlN}{160}
\newcommand{\TnVExcess}{382}
\newcommand{\TnVExcessOneAh}{207}
\newcommand{\TucD}{56}
\newcommand{\TucMV}{$-3.75$}
\newcommand{\TucRh}{162}
\newcommand{\TwoAhArcmin}{21}
\newcommand{\UgaliRichness}{12,560}
\newcommand{\VelZp}{1.5}
\newcommand{\Vsys}{$161.7^{+1.8}_{-1.4}$}
\newcommand{\VtwoOneN}{815}
\newcommand{\VtwoOneVmax}{96}
\newcommand{\WinBrA}{10.0}
\newcommand{\WinBrRh}{144}

%% file: authors.tex
\suppressAffiliations

\author[0000-0003-2229-011X, gname='Risa', sname='Wechsler']{R.~H.~Wechsler}
\affiliation{Kavli Institute for Particle Astrophysics and Cosmology, Stanford University, Stanford, CA 94305, USA}
\affiliation{Department of Physics, Stanford University, Stanford, CA 94305, USA}
\affiliation{SLAC National Accelerator Laboratory, Menlo Park, CA 94025, USA}
\email{rwechsler@stanford.edu}
\correspondingauthor{R.~H.~Wechsler}
\email{rwechsler@stanford.edu}

\author[0000-0003-2094-9128, gname='Christian', sname='Aganze']{C.~Aganze}
\affiliation{Kavli Institute for Particle Astrophysics and Cosmology, Stanford University, Stanford, CA 94305, USA}
\email{caganze@stanford.edu}

\author[0000-0002-7155-679X, gname='Anirudh', sname='Chiti']{A.~Chiti}
\affiliation{Kavli Institute for Particle Astrophysics and Cosmology, Stanford University, Stanford, CA 94305, USA}
\email{achiti@stanford.edu}

\author[0000-0003-2644-135X, gname='Sergey', sname='Koposov']{S.~E.~Koposov}
\affiliation{Institute for Astronomy, University of Edinburgh, Royal Observatory, Blackford Hill, Edinburgh EH9 3HJ, UK}
\affiliation{Institute of Astronomy, University of Cambridge, Madingley Road, Cambridge CB3 0HA, UK}
\email{skoposov@ed.ac.uk}

\author[0000-0002-9110-6163, gname='Ting', sname='Li']{T.~S.~Li}
\affiliation{Department of Astronomy \& Astrophysics, University of Toronto, Toronto, ON M5S 3H4, Canada}
\email{ting.li@astro.utoronto.ca}

\author[0000-0003-0105-9576, gname='Gustavo', sname='Medina']{G.~E.~Medina}
\affiliation{Kapteyn Astronomical Institute, University of Groningen, P.O.Box 880, 9700 AV Groningen, The Netherlands}
\email{medina@astro.rug.nl}

\author[0000-0002-6667-7028, gname='Constance', sname='Rockosi']{C.~M.~Rockosi}
\affiliation{Department of Astronomy \& Astrophysics, University of California, Santa Cruz, 1156 High Street, Santa Cruz, CA 95064, USA}
\email{crockosi@ucsc.edu}

\author[0000-0002-7393-3595, gname='Nathan', sname='Sandford']{N.~R.~Sandford}
\affiliation{Department of Astronomy \& Astrophysics, University of California, Santa Cruz, 1156 High Street, Santa Cruz, CA 95064, USA}
\email{nathan_sandford@ucsc.edu}

\author[gname='Jessica Nicole', sname='Aguilar']{J.~Aguilar}
\affiliation{Lawrence Berkeley National Laboratory, 1 Cyclotron Road, Berkeley, CA 94720, USA}
\email{jaguilar@lbl.gov}

\author[0000-0001-6098-7247, gname='Steven', sname='Ahlen']{S.~Ahlen}
\affiliation{Department of Physics, Boston University, 590 Commonwealth Avenue, Boston, MA 02215 USA}
\email{ahlen@bu.edu}

\author[0000-0003-0467-5438, gname='Florian', sname='Beutler']{F.~Beutler}
\affiliation{Institute for Astronomy, University of Edinburgh, Royal Observatory, Blackford Hill, Edinburgh EH9 3HJ, UK}
\email{florian.beutler@ed.ac.uk}

\author[0000-0001-9712-0006, gname='Davide', sname='Bianchi']{D.~Bianchi}
\affiliation{Dipartimento di Fisica ``Aldo Pontremoli'', Universit\`a degli Studi di Milano, Via Celoria 16, I-20133 Milano, Italy}
\affiliation{INAF-Osservatorio Astronomico di Brera, Via Brera 28, 20122 Milano, Italy}
\email{davide.bianchi1@unimi.it}

\author[gname='David', sname='Brooks']{D.~Brooks}
\affiliation{Department of Physics \& Astronomy, University College London, Gower Street, London, WC1E 6BT, UK}
\email{david.brooks@ucl.ac.uk}

\author[0000-0003-3044-5150, gname='Aurelio', sname='Carnero Rosell']{A.~Carnero Rosell}
\affiliation{Departamento de Astrof\'{\i}sica, Universidad de La Laguna (ULL), E-38206, La Laguna, Tenerife, Spain}
\affiliation{Instituto de Astrof\'{\i}sica de Canarias, C/ V\'{\i}a L\'{a}ctea, s/n, E-38205 La Laguna, Tenerife, Spain}
\email{acarnero@iac.es}

\author[gname='Todd', sname='Claybaugh']{T.~Claybaugh}
\affiliation{Lawrence Berkeley National Laboratory, 1 Cyclotron Road, Berkeley, CA 94720, USA}
\email{tmclaybaugh@lbl.gov}

\author[0000-0001-8274-158X, gname='Andrew', sname='Cooper']{A.~P.~Cooper}
\affiliation{Institute of Astronomy and Department of Physics, National Tsing Hua University, 101 Kuang-Fu Rd. Sec. 2, Hsinchu 30013, Taiwan}
\email{apcooper@gapp.nthu.edu.tw}

\author[0000-0002-2169-0595, gname='Andrei', sname='Cuceu']{A.~Cuceu}
\affiliation{Lawrence Berkeley National Laboratory, 1 Cyclotron Road, Berkeley, CA 94720, USA}
\email{acuceu@lbl.gov}

\author[0000-0002-1769-1640, gname='Axel ', sname='de la Macorra']{A.~de la Macorra}
\affiliation{Instituto de F\'{\i}sica, Universidad Nacional Aut\'{o}noma de M\'{e}xico,  Circuito de la Investigaci\'{o}n Cient\'{\i}fica, Ciudad Universitaria, Cd. de M\'{e}xico  C.~P.~04510,  M\'{e}xico}
\email{macorra@fisica.unam.mx}

\author[gname='Peter', sname='Doel']{P.~Doel}
\affiliation{Department of Physics \& Astronomy, University College London, Gower Street, London, WC1E 6BT, UK}
\email{apd@star.ucl.ac.uk}

\author[0000-0002-3033-7312, gname='Andreu', sname='Font-Ribera']{A.~Font-Ribera}
\affiliation{Instituci\'{o} Catalana de Recerca i Estudis Avan\c{c}ats, Passeig de Llu\'{\i}s Companys, 23, 08010 Barcelona, Spain}
\affiliation{Institut de F\'{i}sica d’Altes Energies (IFAE), The Barcelona Institute of Science and Technology, Edifici Cn, Campus UAB, 08193 Bellaterra (Barcelona), Spain}
\email{afont@ifae.es}

\author[0000-0002-2890-3725, gname='Jaime E.', sname='Forero-Romero']{J.~E.~Forero-Romero}
\affiliation{Departamento de F\'isica, Universidad de los Andes, Cra. 1 No. 18A-10, Edificio Ip, CP 111711, Bogot\'a, Colombia}
\affiliation{Observatorio Astron\'omico, Universidad de los Andes, Cra. 1 No. 18A-10, Edificio H, CP 111711 Bogot\'a, Colombia}
\email{je.forero@uniandes.edu.co}

\author[0000-0001-9632-0815, gname='Enrique', sname='Gaztañaga']{E.~Gaztañaga}
\affiliation{Institut d'Estudis Espacials de Catalunya (IEEC), c/ Esteve Terradas 1, Edifici RDIT, Campus PMT-UPC, 08860 Castelldefels, Spain}
\affiliation{Institute of Cosmology and Gravitation, University of Portsmouth, Dennis Sciama Building, Portsmouth, PO1 3FX, UK}
\affiliation{Institute of Space Sciences, ICE-CSIC, Campus UAB, Carrer de Can Magrans s/n, 08913 Bellaterra, Barcelona, Spain}
\email{gaztanaga@gmail.com}

\author[0000-0003-3142-233X, gname='Satya ', sname='Gontcho A Gontcho']{Satya~{Gontcho A Gontcho}}
\affiliation{University of Virginia, Department of Astronomy, Charlottesville, VA 22904, USA}
\email{satya@virginia.edu}

\author[gname='Gaston', sname='Gutierrez']{G.~Gutierrez}
\affiliation{Fermi National Accelerator Laboratory, PO Box 500, Batavia, IL 60510, USA}
\email{gaston@fnal.gov}

\author[0000-0002-6024-466X, gname='Mustapha', sname='Ishak']{M.~Ishak}
\affiliation{Department of Physics, The University of Texas at Dallas, 800 W. Campbell Rd., Richardson, TX 75080, USA}
\email{mishak@utdallas.edu}

\author[gname='Robert', sname='Kehoe']{R.~Kehoe}
\affiliation{Department of Physics, Southern Methodist University, 3215 Daniel Avenue, Dallas, TX 75275, USA}
\email{kehoe@physics.smu.edu}

\author[0000-0001-6356-7424, gname='Anthony', sname='Kremin']{A.~Kremin}
\affiliation{Lawrence Berkeley National Laboratory, 1 Cyclotron Road, Berkeley, CA 94720, USA}
\email{akremin@lbl.gov}

\author[0000-0002-1134-9035, gname='Ofer', sname='Lahav']{O.~Lahav}
\affiliation{Department of Physics \& Astronomy, University College London, Gower Street, London, WC1E 6BT, UK}
\email{o.lahav@ucl.ac.uk}

\author[0000-0003-1838-8528, gname='Martin', sname='Landriau']{M.~Landriau}
\affiliation{Lawrence Berkeley National Laboratory, 1 Cyclotron Road, Berkeley, CA 94720, USA}
\email{mlandriau@lbl.gov}

\author[0000-0001-7178-8868, gname='Laurent', sname='Le Guillou']{L.~Le~Guillou}
\affiliation{Sorbonne Universit\'{e}, CNRS/IN2P3, Laboratoire de Physique Nucl\'{e}aire et de Hautes Energies (LPNHE), FR-75005 Paris, France}
\email{llg@lpnhe.in2p3.fr}

\author[0000-0002-1125-7384, gname='Aaron', sname='Meisner']{A.~Meisner}
\affiliation{NSF NOIRLab, 950 N. Cherry Ave., Tucson, AZ 85719, USA}
\email{aaron.meisner@noirlab.edu}

\author[0000-0002-6610-4836, gname='Ramon', sname='Miquel']{R.~Miquel}
\affiliation{Instituci\'{o} Catalana de Recerca i Estudis Avan\c{c}ats, Passeig de Llu\'{\i}s Companys, 23, 08010 Barcelona, Spain}
\affiliation{Institut de F\'{i}sica d’Altes Energies (IFAE), The Barcelona Institute of Science and Technology, Edifici Cn, Campus UAB, 08193 Bellaterra (Barcelona), Spain}
\email{rmiquel@ifae.es}

\author[0000-0002-2733-4559, gname='John', sname='Moustakas']{J.~Moustakas}
\affiliation{Department of Physics and Astronomy, Siena University, 515 Loudon Road, Loudonville, NY 12211, USA}
\email{jmoustakas@siena.edu}

\author[0000-0002-4637-2868, gname='Enrique', sname='Paillas']{E.~Paillas}
\affiliation{Instituto de Estudios Astrof\'isicos, Facultad de Ingenier\'ia y Ciencias, Universidad Diego Portales, Av. Ej\'ercito Libertador 441, Santiago, Chile}
\email{enrique.paillas@udp.cl}

\author[0000-0002-0644-5727, gname='Will', sname='Percival']{W.~J.~Percival}
\affiliation{Department of Physics and Astronomy, University of Waterloo, 200 University Ave W, Waterloo, ON N2L 3G1, Canada}
\affiliation{Perimeter Institute for Theoretical Physics, 31 Caroline St. North, Waterloo, ON N2L 2Y5, Canada}
\affiliation{Waterloo Centre for Astrophysics, University of Waterloo, 200 University Ave W, Waterloo, ON N2L 3G1, Canada}
\email{will.percival@uwaterloo.ca}

\author[0000-0001-7145-8674, gname='Francisco', sname='Prada']{F.~Prada}
\affiliation{Instituto de Astrof\'{i}sica de Andaluc\'{i}a (CSIC), Glorieta de la Astronom\'{i}a, s/n, E-18008 Granada, Spain}
\email{fprada@iaa.es}

\author[0000-0001-6979-0125, gname='Ignasi', sname='Pérez-Ràfols']{I.~P\'erez-R\`afols}
\affiliation{Departament de F\'isica, EEBE, Universitat Polit\`ecnica de Catalunya, c/Eduard Maristany 10, 08930 Barcelona, Spain}
\email{ignasi.perez.rafols@upc.edu}

\author[0000-0002-3500-6635, gname='Corentin', sname='Ravoux']{C.~Ravoux}
\affiliation{Universit\'{e} Clermont-Auvergne, CNRS, LPCA, 63000 Clermont-Ferrand, France}
\email{corentin.ravoux@clermont.in2p3.fr}

\author[gname='Graziano', sname='Rossi']{G.~Rossi}
\affiliation{Department of Physics and Astronomy, Sejong University, 209 Neungdong-ro, Gwangjin-gu, Seoul 05006, Republic of Korea}
\email{graziano@sejong.ac.kr}

\author[0000-0002-0394-0896, gname='Rossana', sname='Ruggeri']{R.~Ruggeri}
\affiliation{Queensland University of Technology,  School of Chemistry \& Physics, George St, Brisbane 4001, Australia}
\email{rossana.ruggeri@qut.edu.au}

\author[0000-0002-1609-5687, gname='Lado', sname='Samushia']{L.~Samushia}
\affiliation{Abastumani Astrophysical Observatory, Tbilisi, GE-0179, Georgia}
\affiliation{Department of Physics, Kansas State University, 116 Cardwell Hall, Manhattan, KS 66506, USA}
\email{lado@phys.ksu.edu}

\author[0000-0002-9646-8198, gname='Eusebio', sname='Sanchez']{E.~Sanchez}
\affiliation{CIEMAT, Avenida Complutense 40, E-28040 Madrid, Spain}
\email{eusebio.sanchez@ciemat.es}

\author[0000-0002-0408-5633, gname='Christoph', sname='Saulder']{C.~Saulder}
\affiliation{Max Planck Institute for Extraterrestrial Physics, Gie\ss enbachstra\ss e 1, 85748 Garching, Germany}
\email{csaulder@mpe.mpg.de}

\author[gname='David', sname='Schlegel']{D.~Schlegel}
\affiliation{Lawrence Berkeley National Laboratory, 1 Cyclotron Road, Berkeley, CA 94720, USA}
\email{djschlegel@lbl.gov}

\author[0000-0002-3461-0320, gname='Joseph Harry', sname='Silber']{J.~Silber}
\affiliation{Lawrence Berkeley National Laboratory, 1 Cyclotron Road, Berkeley, CA 94720, USA}
\email{jhsilber@lbl.gov}

\author[0000-0002-2949-2155, gname='Małgorzata', sname='Siudek']{M.~Siudek}
\affiliation{Institute of Space Sciences, ICE-CSIC, Campus UAB, Carrer de Can Magrans s/n, 08913 Bellaterra, Barcelona, Spain}
\affiliation{Instituto de Astrof\'{\i}sica de Canarias, C/ V\'{\i}a L\'{a}ctea, s/n, E-38205 La Laguna, Tenerife, Spain}
\email{msiudek@iac.es}

\author[0000-0003-1704-0781, gname='Gregory', sname='Tarlé']{G.~Tarl\'{e}}
\affiliation{University of Michigan, 500 S. State Street, Ann Arbor, MI 48109, USA}
\email{gtarle@umich.edu}

\author[gname='Benjamin Alan', sname='Weaver']{B.~A.~Weaver}
\affiliation{NSF NOIRLab, 950 N. Cherry Ave., Tucson, AZ 85719, USA}
\email{benjamin.weaver@noirlab.edu}

\author[0000-0002-6684-3997, gname='Hu', sname='Zou']{H.~Zou}
\affiliation{National Astronomical Observatories, Chinese Academy of Sciences, A20 Datun Road, Chaoyang District, Beijing, 100101, P.~R.~China}
\email{zouhu@nao.cas.cn}

%% file: ack_local.tex
We thank Oleg Gnedin and Ray Carlberg for comments and questions that improved the draft, and the DESI Milky Way working group for their contributions to the DESI sample that enabled Virgo IV's spectroscopic confirmation. This work received support from the Kavli Institute for Particle Astrophysics and Cosmology at Stanford and SLAC, and from
the U.S. Department of Energy under contract number DE-AC02-76SF00515 to SLAC National Accelerator Laboratory. This
work used the resources of the SLAC Shared Science Data Facility (S3DF) at SLAC National Accelerator Laboratory. S3DF
is a shared High-Performance Computing facility, operated by SLAC, that supports the scientific and data-intensive
computing needs of all experimental facilities and programs of the SLAC National Accelerator Laboratory. SLAC is
operated by Stanford University for the U.S.\ Department of Energy's Office of Science. This research also made use of
computational resources at the National Energy Research Scientific Computing Center, a DOE Office of Science User
Facility supported by the Office of Science of the U.S. Department of Energy under Contract No. DE-AC02-05CH11231. The authors are
thankful for the support of the SLAC and NERSC computational teams. This work was performed in part at Aspen Center for
Physics, which is supported by National Science Foundation grant PHY-2210452.

Some of the computing for this project was performed on the Sherlock cluster. We would like to thank Stanford University and Stanford Research Computing for providing computational resources and support that contributed to these research results.

%% file: ack_desi.tex
This material is based upon work supported by the U.S. Department of Energy (DOE), Office of Science, Office of
High-Energy Physics, under Contract No. DE--AC02--05CH11231, and by the National Energy Research Scientific Computing
Center, a DOE Office of Science User Facility under the same contract. Additional support for DESI was provided by the
U.S. National Science Foundation (NSF), Division of Astronomical Sciences under Contract No. AST-0950945 to the NSF's
National Optical-Infrared Astronomy Research Laboratory; the Science and Technology Facilities Council of the United
Kingdom; the Gordon and Betty Moore Foundation; the Heising-Simons Foundation; the French Alternative Energies and
Atomic Energy Commission (CEA); the Secretariat of Science, Humanities, Technology and Innovation (SECIHTI) of Mexico;
the Ministry of Science, Innovation and Universities of Spain (MICIU/AEI/10.13039/501100011033), and by the DESI Member
Institutions: \url{https://www.desi.lbl.gov/collaborating-institutions}.

The DESI Legacy Imaging Surveys consist of three individual and complementary projects: the Dark Energy Camera Legacy
Survey (DECaLS), the Beijing-Arizona Sky Survey (BASS), and the Mayall z-band Legacy Survey (MzLS). DECaLS, BASS and
MzLS together include data obtained, respectively, at the Blanco telescope, Cerro Tololo Inter-American Observatory,
NSF's NOIRLab; the Bok telescope, Steward Observatory, University of Arizona; and the Mayall telescope, Kitt Peak
National Observatory, NOIRLab. NOIRLab is operated by the Association of Universities for Research in Astronomy (AURA)
under a cooperative agreement with the National Science Foundation. Pipeline processing and analyses of the data were
supported by NOIRLab and the Lawrence Berkeley National Laboratory. Legacy Surveys also uses data products from the
Near-Earth Object Wide-field Infrared Survey Explorer (NEOWISE), a project of the Jet Propulsion Laboratory/California
Institute of Technology, funded by the National Aeronautics and Space Administration. Legacy Surveys was supported by:
the Director, Office of Science, Office of High Energy Physics of the U.S. Department of Energy; the National Energy
Research Scientific Computing Center, a DOE Office of Science User Facility; the U.S. National Science Foundation,
Division of Astronomical Sciences; the National Astronomical Observatories of China, the Chinese Academy of Sciences
and the Chinese National Natural Science Foundation. LBNL is managed by the Regents of the University of California
under contract to the U.S. Department of Energy. The complete acknowledgments can be found at
\url{https://www.legacysurvey.org/}.

Any opinions, findings, and conclusions or recommendations expressed in this material are those of the author(s) and
do not necessarily reflect the views of the U.~S. National Science Foundation, the U.~S. Department of Energy, or any
of the listed funding agencies.

The authors are honored to be permitted to conduct scientific research on I'oligam Du'ag (Kitt Peak), a mountain with
particular significance to the Tohono O'odham Nation.

%% file: tables/distances.tex
$M_G$--\feh, systemic \feh\ (adopted)$^a$ & RR Lyrae & 18.74 & $\pm 0.05$ & 3.7 \\
Period--Wesenheit--\feh$^b$ & RR Lyrae & 18.81 & $^{+0.26}_{-0.24}$ & 2.4 \\
$M_G$--\feh, per-star period-based \feh$^c$ & RR Lyrae & 18.95 & $\pm 0.26$ & 2.9 \\
PS1 period--luminosity$^d$ & RR Lyrae (RRab) & 18.75 & $^{+0.14}_{-0.13}$ & 2.7 \\
Blue horizontal branch, $(g-r)_0$ color$^e$ & BHB & 18.79 & $\pm 0.10$ & 2 \\

%% file: tables/rrl.tex
R1 & 5.5 & RRc & 0.3764 & 19.32 & 18.76 & 18.95 & 19.05 & \nodata & 1.00$^\dagger$ \\
R2 & 6.0 & RRab & 0.5933 & 18.41 & 17.85 & 17.86 & 18.20 & 17.74 & 0.00$^\dagger$ \\
R3 & 10.1 & RRab & 0.5777 & 19.53 & 18.97 & 18.79 & 18.60 & 18.76 & 0.00$^\dagger$ \\
R4 & 12.3 & RRab & 0.7638 & 19.28 & 18.71 & 18.59 & \nodata & 18.72 & 1.00$^\dagger$ \\
R5 & 14.7 & RRab & 0.6153 & 19.31 & 18.76 & 18.93 & 18.82 & 18.62 & 0.00 \\
R6 & 18.5 & RRab & 0.6283 & 19.58 & 19.01 & \nodata & \nodata & 18.76 & 0.00 \\
R7 & 20.3 & RRab & 0.6946 & 19.32 & 18.75 & \nodata & 18.88 & 18.77 & 1.00$^\dagger$ \\
R8 & 29.1 & RRab & 0.6383 & 19.26 & 18.69 & 18.45 & \nodata & 18.58 & 0.00 \\
R9 & 42.6 & RRc & 0.3589 & 19.41 & 18.82 & 18.62 & \nodata & \nodata & 0.00$^\dagger$ \\
R10 & 51.3 & RRab & 0.6231 & 19.33 & 18.76 & 18.56 & \nodata & 18.57 & 0.00 \\
R11 & 54.5 & RRab & 0.4711 & 20.17 & 19.58 & \nodata & \nodata & \nodata & 0.00 \\
R12 & 55.9 & RRab & 0.6078 & 19.32 & 18.75 & 18.83 & \nodata & 18.64 & 0.00 \\
R13 & 57.6 & RRab & 0.6569 & 19.25 & 18.67 & 18.62 & \nodata & 18.55 & 0.00 \\
R14 & 57.8 & RRab & 0.6242 & 15.46 & 14.90 & 14.67 & 14.96 & 14.92 & 0.00$^\dagger$ \\
R15 & 61.4 & RRab & 0.5807 & 19.26 & 18.68 & 19.05 & 18.45 & 18.58 & 0.00$^\dagger$ \\
R16 & 62.9 & RRc & 0.3373 & 19.33 & 18.73 & 18.69 & \nodata & \nodata & 0.00$^\dagger$ \\
R17 & 64.5 & RRab & 0.5755 & 19.43 & 18.80 & 19.06 & \nodata & 18.66 & 0.00$^\dagger$ \\

%% file: tables/members_identified.tex
1 & 6336964627360785152 & 221.7296 & $-$5.6549 & 17.24 & 18.8 & $159.9 \pm 1.5$ & $-2.24 \pm 0.07$ & $-2.30$ & RGB & 3 & 61 & 1.00 & 1.00 \\
2 & 6336984998390343552 & 221.4673 & $-$5.4893 & 17.96 & 9.9 & $161.7 \pm 1.0$ & $-1.63 \pm 0.04$ & $-1.87$ & RGB & 4 & 69 & 1.00 & 1.00 \\
3 & 6337832584416301824 & 221.4799 & $-$5.3026 & 18.58 & 7.4 & $156.1 \pm 1.7$ & $-3.59 \pm 0.11$ & $-2.99$ & RGB & 4 & 66 & 1.00 & 1.00 \\
4 & 6336982421409969280 & 221.5684 & $-$5.4761 & 18.83 & 5.3 & $164.9 \pm 2.1$ & $-1.66 \pm 0.12$ & $-1.12$ & RGB & 1 & 16 & 1.00 & 1.00 \\
5 & 6336983211683933184 & 221.4727 & $-$5.5339 & 19.18 & 12.3 & $164.8 \pm 3.8$ & $-1.92 \pm 0.20$ & $-1.99$ & RGB & 1 & 11 & 1.00 & 1.00 \\
6 & 6337831381825451904 & 221.4730 & $-$5.3608 & 19.20 & 5.8 & $172.8 \pm 5.4$ & $-2.30 \pm 0.24$ & \nodata & RGB & 1 & 11 & 1.00 & 1.00 \\
7 & 6337076841970695424 & 221.6214 & $-$5.4185 & 19.22 & 4.3 & $159.4 \pm 3.3$ & $-2.30 \pm 0.17$ & $-2.26$ & RGB & 2 & 17 & 1.00 & 1.00 \\
8 & 6336978366960770176 & 221.4600 & $-$5.6490 & 19.40 & 20.3 & $145.9 \pm 4.7$ & $-1.64 \pm 0.21$ & \nodata & RRL & 1 & 7 & 0.90 & 0.79 \\
9 & 6336981974733361280 & 221.5801 & $-$5.5071 & 19.42 & 7.3 & $169.8 \pm 6.5$ & $-1.61 \pm 0.34$ & \nodata & BHB & 2 & 12 & 1.00 & 1.00 \\
10 & 6337081995931516032 & 221.7069 & $-$5.3323 & 19.48 & 12.3 & $160.1 \pm 9.4$ & $-2.80 \pm 0.36$ & \nodata & RRL & 1 & 7 & 0.97 & 0.81 \\
11 & 6336984826591645696 & 221.5069 & $-$5.5080 & 19.54 & 9.2 & $165.0 \pm 4.0$ & $-0.55 \pm 0.20$ & \nodata & BHB & 4 & 29 & 1.00 & 1.00 \\
12 & 6337803790955536512 & 220.8258 & $-$5.1354 & 20.66 & 49.1 & $160.2 \pm 5.8$ & $-1.19 \pm 0.30$ & \nodata & RGB & 2 & 7 & 0.13 & 0.92 \\